\documentclass[sigconf, nonacm]{acmart}

\usepackage{pvldb}
\usepackage{enumitem}
\usepackage{graphbox}
\usepackage{listings}
\usepackage{subcaption}
\usepackage{makecell}
\usepackage{balance}
\usepackage{hhline}
\usepackage{amsmath}
\usepackage{multirow}
\usepackage{xcolor}
\usepackage{algcompatible}
\usepackage{soul}
\usepackage{xspace}
\usepackage{hyperref}
\usepackage{diagbox}
\usepackage[utf8]{inputenc}
\hypersetup{pdfencoding=unicode}
\inputencoding{utf8}
\usepackage{colorprofiles}
\usepackage{cleveref}
\usepackage{booktabs}
\usepackage{array}

\usepackage{tikz}
\usetikzlibrary{arrows.meta}

\usepackage[labelformat=simple,subrefformat=parens]{subcaption}

\renewcommand\vldbdoi{XX.XX/XXX.XX}
\renewcommand\vldbpages{XXX-XXX}
\renewcommand\vldbavailabilityurl{https://github.com/chahk0129/PoCo-Tree} 

\begin{document}
\definecolor{caribbeangreen}{rgb}{0.0, 0.8, 0.6}
\newcommand{\hcha}[1]{\textbf{\color{violet}[hk] #1}}
\newcommand{\yxy}[1]{{\color{red}[yxy] #1}}
\newcommand{\rev}[1]{\textbf{\color{blue}#1}}

\newcommand{\work}{PoCo-Tree\xspace}
\DeclareRobustCommand{\physicalpointer}{%
  \tikz[baseline=-0.5ex]{%
    \draw[-{Triangle[length=4pt,width=5pt]}, black, thick]
      (0,0) -- (0.4,0);%
  }%
}
\DeclareRobustCommand{\logicalpointer}{%
  \tikz[baseline=-0.5ex]{%
    \draw[-{Triangle[length=4pt,width=5pt]}, gray, dashed, thick]
      (0,0) -- (0.4,0);%
  }%
}

\title{PoCo-Tree: Pointer-Coalesced Tree for Time-Series Databases}

\author{Hokeun Cha}
\affiliation{%
  \institution{University of Wisconsin-Madison}
  \city{Madison}
  \state{WI}
  \country{United States}
}
\email{hcha@cs.wisc.edu}

\author{Haojun Liao}
\affiliation{
  \institution{TDengine}
  \city{Beijing}
  \country{China}
}
\email{hjliao@taosdata.com}

\author{Jeff Tao}
\affiliation{
  \institution{TDengine}
  \city{Beijing}
  \country{China}
}
\email{jhtao@taosdata.com}

\author{Xiangyao Yu}
\affiliation{%
  \institution{University of Wisconsin-Madison}
  \city{Madison}
  \state{WI}
  \country{United States}
}
\email{yxy@cs.wisc.edu}

\begin{abstract}
Indexes are fundamental to efficient data access, and their storage efficiency becomes increasingly important as data volumes grow. While various techniques have been proposed to reduce index storage overhead, they primarily focus on index keys through data compression and learned models. However, these techniques do not directly address the storage overhead of pointers connecting index nodes. Unlike keys, which exhibit patterns that can be exploited for compression or modeling, pointers typically represent arbitrary page locations and are less amenable to such techniques. 


In this work, we present \work, a new index design that reduces pointer storage overhead by grouping physically contiguous pages into blocks and replacing individual page pointers with a single block pointer. This pointer coalescing frees space for additional keys, increasing node fan-out while preserving page-level I/O. We further introduce two optimization techniques, dynamic block sizing and adaptive redistribution, to improve space utilization at both the block and page levels. 
Our evaluation across diverse datasets and workloads shows that \work achieves up to 1.9$\times$ and 9.5$\times$ higher throughput, and 3.1$\times$ and 20.5$\times$ smaller index footprints, compared with an optimized B-Tree and state-of-the-art learned indexes, respectively.

\end{abstract}

\maketitle


\section{Introduction}

\begin{figure}[t]
    \centering
    \includegraphics[width=0.95\linewidth]{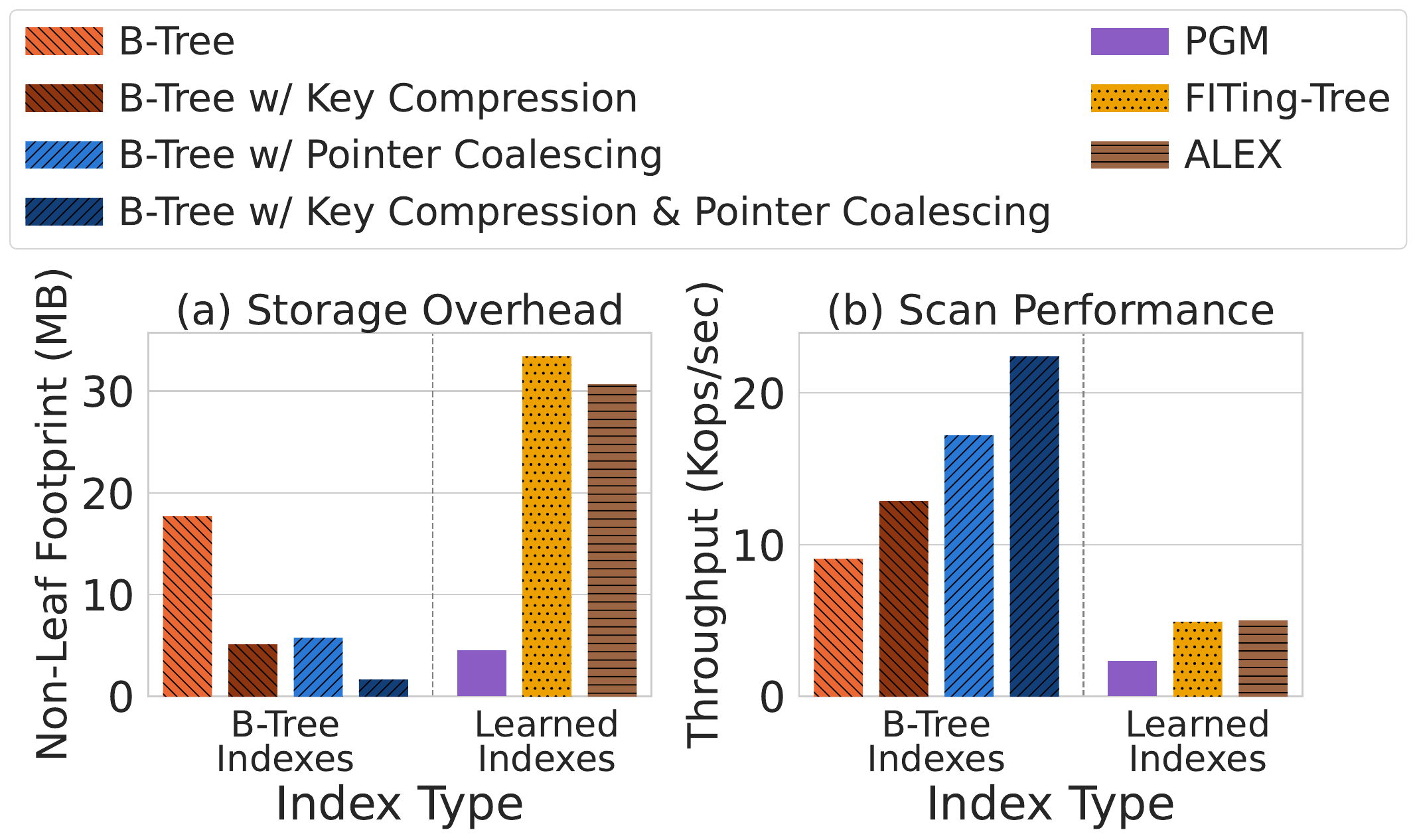}
    \caption{Performance summary of indexes.
    }
    \label{fig:perf_summary}
\end{figure}


Indexes are fundamental to efficient data access in database systems, making their storage efficiency an important consideration in index design.
As data volumes grow in data-intensive applications, including modern machine learning, emerging agentic workloads, and time-series applications, the cumulative storage overhead of index keys, pointers, and other structural metadata can become substantial~\cite{agenticDB, meta_data_storage_ingestion, iotdata2013, db2eventstore}.
Moreover, index representation directly influences query efficiency as storage optimizations can introduce additional costs for data access and index maintenance.

The database community has explored various approaches to reducing index storage overhead, particularly through key compression techniques such as frame-of-reference~\cite{frame_of_reference, adaptive_lossless_compression}, delta encoding~\cite{delta, gorilla}, and prefix/suffix compression~\cite{prefixbtree, luw, pkbtree}.
These techniques exploit regularities in index keys, including small differences between adjacent values and shared prefixes or suffixes. 
However, they do not directly address the storage overhead of index pointers. 
Although pointers are essential for maintaining the structural organization of an index, they incur non-negligible storage overhead and limit the number of keys that fit in each index node. 
Unlike sorted index keys, which exhibit patterns amenable to compression, pointers typically represent arbitrary page offsets or memory addresses and are therefore less amenable to conventional compression techniques.

Another line of research aims to reduce index storage overhead through learned indexes, which use linear models to approximate the mapping from keys to their positions~\cite{disk_learnedinex, rmi, pgm, fitingtree, alex, lipp}.
By replacing the conventional index structure with compact models, learned indexes reduce the amount of explicitly stored index information.
However, these models primarily capture the relationship between keys and their positions, rather than the pointers connecting index nodes.
Since pointer values generally lack the regularity required for effective linear modeling, reducing pointer storage remains a distinct challenge.

We make a key observation that pointer storage overhead can be reduced by exploiting the physical locality of index pages. For example, in a B-Tree, each child page is referenced by an individual pointer, even when multiple child pages reside in contiguous physical locations. Instead of maintaining a separate pointer for each page, we can group contiguous pages into a block and reference the entire block using a single pointer. We refer to this technique as \textit{pointer coalescing}. By reducing the number of pointers, pointer coalescing frees up space for additional keys within index nodes. Moreover, this approach is complementary to key compression, as the two techniques independently reduce the storage overhead of pointers and keys, respectively.

Figure~\ref{fig:perf_summary} compares the index footprint and scan performance of a B-Tree, B-Trees enhanced with key compression, pointer coalescing, and both techniques, alongside learned indexes, on the FB dataset described in Section~\ref{sec:eval:dataset}.
Pointer coalescing reduces the index footprint compared with the baseline B-Tree while improving scan performance by enabling multiple contiguous pages to be fetched in a single I/O request.
Combining pointer coalescing with key compression achieves the best of both worlds, further reducing the footprint while retaining the scan performance benefits of pointer coalescing.
In particular, the combined approach outperforms all other evaluated indexes, including learned indexes, in both metrics.
These results demonstrate the benefits of jointly optimizing pointer and key storage through a block-based index organization.

Motivated by these observations, we present Pointer-Coalesced Tree (\work\footnote{Poco also means \textit{little} in Spanish.}), a new index design that realizes pointer coalescing while maintaining efficient query performance.
\work groups physically contiguous pages into a block and replaces their individual page pointers with a single block pointer. By reducing pointer storage overhead, \work accommodates more keys per node, increasing node fan-out and potentially reducing the number of tree nodes required to index data. Despite its block-based organization, \work preserves page-based I/O for index traversal. Each block entry stores a block pointer together with fence keys that identify the key ranges of the constituent pages.
Given a search key, \work uses these fence keys to locate the target page within the block and compute its corresponding page offset.


To further improve space utilization of \work, we introduce two complementary optimization techniques, \textit{dynamic block sizing} and \textit{adaptive redistribution}.
Dynamic block sizing adapts the size of a block to its utilization, avoiding wasted space from allocating large blocks when only a small number of pages are needed.
Each block initially consists of a single page and gradually expands as its pages fill, up to a predefined size threshold.
When a block reaches its maximum size and a page overflows, \work splits the block by allocating a new, small block and migrating only a small amount of data, allowing both blocks to maintain high utilization.

Adaptive redistribution further improves space utilization by balancing the occupancy of pages within a block.
It dynamically migrates records from highly utilized pages to less utilized ones, reducing wasted space caused by uneven page utilization.
Together, dynamic block sizing and adaptive redistribution improve space utilization at the block and page levels, respectively, complementing the underlying pointer-coalesced organization.

We evaluate \work against a range of state-of-the-art indexes, including a B-Tree and learned indexes, across diverse workloads. 
Our results show that \work consistently outperforms the competing indexes in the evaluated scenarios while maintaining a small index footprint and incurring fewer disk I/Os.

The contributions of this paper are as follows:
\begin{itemize}[leftmargin=*]
    \item We introduce \work, a new index design that coalesces multiple page pointers into a single block pointer, reducing pointer overhead and allowing each node to store more keys.
    \item We develop dynamic block sizing and adaptive redistribution optimization techniques to improve space utilization at both block and page levels under diverse key distributions.
    \item We comprehensively evaluate \work against state-of-the-art indexes and demonstrate its benefits in query performance, storage efficiency, and disk I/O across a range of workloads.
\end{itemize}

The rest of this paper is organized as follows.
Section~\ref{sec:background} presents the background and motivation of our work.
We introduce the design of \work and its optimizations in Sections~\ref{sec:design} and~\ref{sec:optimization}, respectively.
Section~\ref{sec:evaluation} presents our empirical evaluation against state-of-the-art indexes.
Section~\ref{sec:related} reviews related work, and Section~\ref{sec:conclusion} concludes this paper.





\section{Background and Motivation}
\label{sec:background}

Index storage efficiency depends on how an indexing structure represents and organizes keys.
Conventional tree-based indexes, such as B-Trees, explicitly store keys and pointers, whereas modern learned indexes use models to approximate the mapping from keys to their positions in the underlying data.
These design choices affect both query processing and storage requirements.
In this section, we examine B-Tree and learned index designs, focusing on how they represent key information, the resulting storage tradeoffs, and their implications for index efficiency.



\subsection{B-Tree Indexing}
\label{sec:btree}
B-Trees maintain keys in sorted order across internal and leaf nodes, supporting efficient point lookups through tree traversal and range scans through linked leaf nodes.
An internal node containing $n$ keys maintains $n+1$ child pointers, each referencing a child node.
Nodes are typically organized into fixed-size pages, which serve as the unit of disk I/O.
The space occupied by keys and pointers therefore determines the number of entries each node can accommodate and, in turn, affects the tree's fan-out.


A higher fan-out allows each node to direct searches among more child nodes, potentially reducing tree height and the number of node accesses required to locate a key.
However, simply increasing node size also increases the amount of data transferred per I/O operation, introducing I/O amplification and degrading query performance~\cite{btreecaching, bftree, bepsilontree}.
This tradeoff motivates techniques that reduce index entry storage overhead, allowing more entries to fit within a fixed-size page while preserving page-level I/O granularity.


A widely used approach is to compress index keys by exploiting regularities in their values or representations.
For numeric keys, frame-of-reference encoding stores a base value and represents each key as an offset from that base, reducing the number of bits required when key values fall within a relatively narrow range~\cite{frame_of_reference, adaptive_lossless_compression}.
Delta encoding instead stores differences between consecutive keys, taking advantage of small gaps between adjacent values~\cite{delta, gorilla}.
For string keys, prefix and suffix compression exploit shared character sequences among neighboring keys to reduce redundant storage~\cite{prefixbtree, luw, pkbtree}.
By reducing the space occupied by keys, these techniques allow more entries to fit within a node, improving storage efficiency and increasing fan-out.

Despite their benefits, key compression techniques primarily target key representations and do not directly reduce pointer overhead.
Keys are sorted and exhibit regularities, such as small differences between adjacent values or shared prefixes and suffixes, that can be exploited for effective compression.
In contrast, pointers typically represent arbitrary page offsets or memory addresses and are less amenable to these key-oriented compression techniques.
In a conventional B-Tree, each internal node entry still requires a child pointer, regardless of how compactly its associated key is encoded.
Therefore, pointer storage continues to constrain node capacity even when key compression is effective.

\work addresses this limitation through pointer coalescing, which reduces pointer overhead and increases node capacity while preserving page-level I/O.
Furthermore, \work remains compatible with existing key compression techniques.
We describe pointer coalescing in detail in Section~\ref{sec:pointer_coalescing}.

\subsection{Learned Indexing}
\label{sec:learned_index}

Learned indexes view an index as a model that maps search keys to record positions in sorted data~\cite{rmi}.
Rather than explicitly storing keys and associated navigation metadata, they use models to predict key positions and locate the target record based on these predictions. 
By replacing much of the explicitly stored index information with compact models, learned indexes can improve storage efficiency.

Many learned index designs use piecewise linear models to approximate the mapping between keys and their positions~\cite{fitingtree, pgm, radixspline, film}.
These models partition the key space into segments and approximate the mapping within each segment using a linear function.
Given a search key, the model predicts its approximate position, after which a local search identifies the target record within the prediction-error bound.
The number and granularity of models determine the tradeoff between model storage and prediction accuracy, which in turn affects search performance.

Learned indexes must also account for prediction errors and the costs of maintaining their underlying data structures.
Depending on the design, auxiliary structures or local searches may be needed to locate records, while dynamic workloads require mechanisms such as adaptive node structures and model rebuilding to accommodate insertions and changes in key distributions~\cite{alex, lipp}.
These design choices introduce tradeoffs among model size, auxiliary storage overhead, update cost, and query performance.
Consequently, the overall storage footprint of a learned index depends not only on its model representation but also on the auxiliary structures used to organize data and manage prediction errors.

Pointer overhead, however, remains a challenge for learned indexes, as pointer values generally lack the regular patterns that linear models exploit.
Since learned indexes involve open design questions across various aspects of their architecture,
we build \work on the well-established B-Tree design and address the challenge of pointer storage overhead through pointer coalescing.

\begin{figure}[t]
    \centering
    \begin{subfigure}{0.8\linewidth}
        \includegraphics[width=\linewidth]{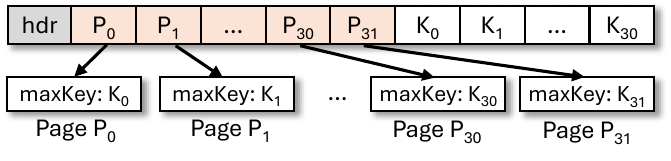}
        \caption{B-Tree node.}\vspace{0.1in}
        \label{fig:layout_btree_node}
    \end{subfigure}
    \begin{subfigure}{0.8\linewidth}
        \includegraphics[width=\linewidth]{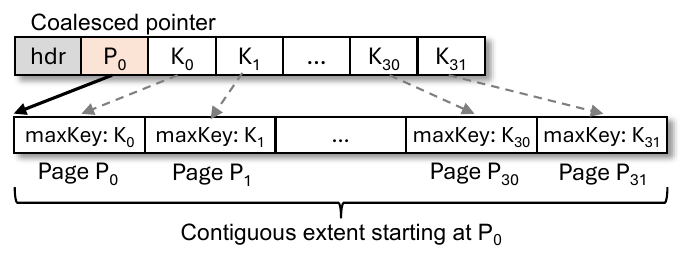}
        \caption{\work node.}\vspace{0.1in}
        \label{fig:layout_pocotree_node}
    \end{subfigure}
    \begin{subfigure}{0.8\linewidth}
        \includegraphics[width=\linewidth]{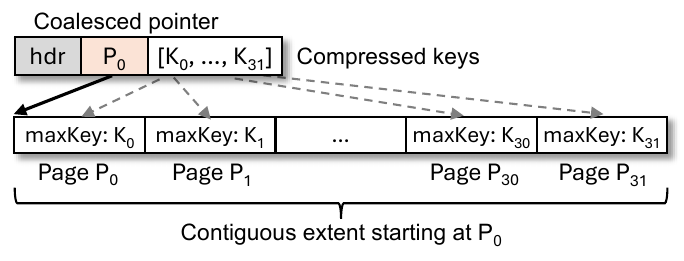}
        \captionsetup{justification=centering}
        \caption{\work node with key compression.}\vspace{0.1in}
        \label{fig:layout_compressed_pocotree_node}
    \end{subfigure}
    \caption{Comparison of node layouts, illustrated with an example
    containing 32 child pages. $P$ denotes a page identifier, and
    $K$ denotes a separator key. A solid black arrow
    (\physicalpointer{}) represents a physical pointer to a child node,
    while a dashed gray arrow (\logicalpointer{}) represents a
    logical pointer to a child page.}
    \label{fig:layout_nodes}
\end{figure}

\section{PoCo-Tree Design}
\label{sec:design}

We present \work, a block-oriented index that reduces pointer storage overhead while preserving efficient page-level data access. 
The key idea is to coalesce pointers to multiple physically contiguous child pages into a single pointer to the first page.
Unlike conventional B-Trees, which store individual pointers to child pages that are typically allocated independently, \work exploits physical page contiguity to reduce pointer storage.
This organization allows logical nodes to span multiple physical pages, increasing node fan-out without requiring an entire logical node to fit within a single page. 
In this section, we describe the design and basic operations of \work, explain its logging and recovery mechanisms, and discuss the limitations of the basic design.


\begin{figure*}[!t]
    \centering
    \includegraphics[width=0.98\linewidth]{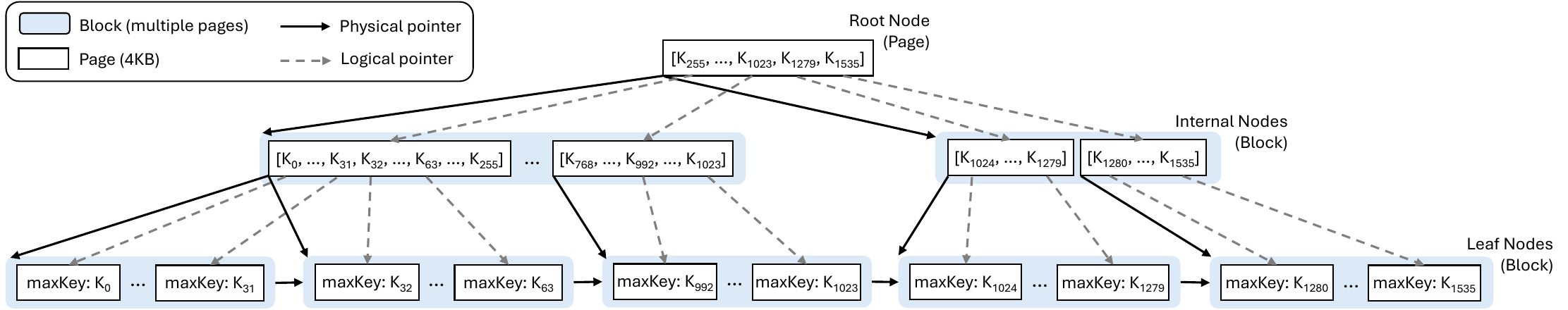}
    \caption{Architecture of \work. 
    }\vspace{0.05in}
    \label{fig:architecture}
\end{figure*}

\subsection{Pointer Coalescing}
\label{sec:pointer_coalescing}
Pointer coalescing reduces pointer storage overhead by grouping multiple physically contiguous pages into a single unit called a \textit{block}. 
A block is a contiguous region of physical storage consisting of multiple pages. Instead of maintaining a separate pointer to each page, \work represents each block with a single pointer.

Figure~\ref{fig:layout_nodes} illustrates the difference between the node layouts of a conventional B-Tree and \work. In a conventional B-Tree, each child page is referenced by an individual pointer. In contrast, \work groups consecutive child pages into a block and stores only a pointer to the first page of the block, together with per-page fence keys that identify the key range covered by each page. These fence keys serve as logical pointers to individual pages, allowing \work to locate the target page without storing a separate physical pointer for every page or reading the entire block.

Consider a node referencing $n$ child pages. A conventional B-Tree stores $n$ child pointers, whereas \work requires only $\lceil n/k \rceil$ block pointers, where $k$ is the number of pages per block. Pointer storage overhead can then be reduced by a factor of $k$. For example, with $k=32$, a node referencing 1,024 child pages requires 1,024 page pointers in a B-Tree but only 32 block pointers in \work. The space saved by pointer coalescing can then be used to accommodate additional keys, potentially reducing the index height.

A conventional B-Tree may also reduce the storage overhead of pointers and potentially reduce its height by increasing the node size, allowing each index node to span multiple physical pages, as discussed in Section~\ref{sec:btree}. However, this approach is fundamentally different from \work. A B-Tree with larger nodes treats each enlarged node as a single access unit, increasing I/O granularity and causing I/O amplification during index traversal~\cite{btreecaching, bftree, bepsilontree}. In contrast, \work retains the original physical page size while allowing individual pages within a block to be accessed independently, which we detail in Section~\ref{sec:operation}. Thus, \work achieves higher node fan-out through pointer coalescing without sacrificing fine-grained page-level access.

Pointer coalescing also complements existing key compression techniques, including frame-of-reference encoding~\cite{frame_of_reference, adaptive_lossless_compression}, delta encoding~\cite{delta, gorilla}, and prefix/suffix compression~\cite{prefixbtree, luw, pkbtree}. As shown in Figure~\ref{fig:layout_nodes}\subref{fig:layout_compressed_pocotree_node}, \work combines pointer coalescing with these techniques to further reduce index storage overhead. By freeing space otherwise occupied by individual pointers, pointer coalescing allows more keys to fit in a node, improving compression effectiveness by exposing a larger set of keys to the compression algorithm. Together, pointer coalescing and key compression achieve the best of both worlds by reducing the storage overhead of both pointers and keys.



\subsection{Data Structure}
\label{sec:data_structure}

Figure~\ref{fig:architecture} illustrates the overall structure of \work. It incorporates pointer coalescing into a hierarchical index whose logical nodes can span multiple physically contiguous pages, decoupling logical node size from physical page size. \work preserves the basic organization of a B-Tree, consisting of internal and leaf nodes. Each node is a logical indexing unit organized as a block of physically contiguous pages, as described in Section~\ref{sec:pointer_coalescing}. Leaf nodes are connected through sibling pointers, as in a B-Tree. The root is a special case that occupies a single page and follows the structure of an internal node. 
Keeping the root compact preserves page-level I/O while allowing other nodes to benefit from pointer coalescing.



Each block node contains up to $k$ physically contiguous pages and is identified by a block pointer. Per-block separator keys guide navigation to the appropriate block, while per-page fence keys identify the key range covered by each page within the selected block. This organization allows \work to navigate across logical nodes and locate individual pages while retaining page-level data access. The block size is configurable, with a default of 32 pages. We evaluate the impact of different block sizes in Section~\ref{sec:eval:blocksize}.

\subsection{Basic Operations}
\label{sec:operation}
\work preserves the search and update semantics of a conventional B-Tree while adopting a block-based node organization. We describe its lookup, scan, insertion, and split operations below.

\subsubsection{Lookup}
By allowing a logical node to span multiple pages, \work increases node fan-out beyond what a single-page node can accommodate. This higher fan-out can potentially reduce the tree height, which determines the number of levels traversed during a lookup operation. Since each level visited requires a page read, fewer levels translate directly into fewer I/O operations.

Given a search key, \work first compares the per-block separator keys in the current node to identify the relevant block. It then examines the per-page fence keys within that block to determine the target child page. \work fetches only the target page and repeats this process until it reaches a leaf page. Since the root is a single-page node, the lookup procedure preserves page-sized I/O granularity despite the larger logical node size.

\subsubsection{Scan}
Scan performance depends on the physical organization of leaf pages and the overhead of accessing them. In a conventional B-Tree, a scan traverses linked leaf pages sequentially, typically issuing a separate page-level I/O request for each page. The identity of the next page is discovered after the current page has been read. In contrast, consecutive pages within a leaf node in \work are physically contiguous and can therefore be fetched together using a single larger I/O request, substantially improving the efficiency of scans.

Tree-based indexes typically support two types of scans to accommodate different query requirements. A count-based scan retrieves the next $N$ keys starting from a given key, whereas a range-based scan retrieves all keys within a specified range defined by two keys. Both types of scans in \work leverage batched I/O but use different strategies to determine the number of pages to fetch.

\noindent\textbf{Count-based scan.} A count-based scan specifies the number of records to retrieve but does not have a fixed endpoint to locate in advance. Therefore, \work adaptively determines the size of each I/O request based on the number of remaining records to complete the scan and the expected occupancy of each page. If the estimate is insufficient, it issues an additional request to retrieve the remaining records.

\noindent\textbf{Range-based scan.} A range-based scan, in contrast, has an explicit endpoint, allowing \work to determine the required pages more precisely. During the tree traversal to locate the first key, the fence keys encountered along the search path often reveal how many pages in the current block fall within the requested range. They may also identify subsequent blocks that are entirely covered by the range. Leveraging this information, \work fetches each relevant block, or the required portion of it, with a single precisely sized I/O. When the available information is insufficient to determine the next I/O request size, \work falls back to reading one page at a time to avoid unnecessary I/O beyond what the scan requires.

Although a B-Tree can obtain similar information during index traversal, it cannot leverage the information to batch page reads because consecutive leaf pages are not guaranteed to be physically contiguous. Therefore, 
\work can process scans with substantially fewer I/O requests.
We evaluate this benefit in Section~\ref{sec:eval:blocksize}.

\subsubsection{Insertion}
To insert a new key, \work traverses the index using the lookup procedure to locate the target leaf page. If the page has sufficient space, \work directly inserts the key as in a conventional B-Tree, without modifying the block structure. If the page overflows, \work invokes the split procedure to accommodate the new key while preserving the index's ordering and balance properties.

\subsubsection{Split}\label{sec:split}
When a page within a block overflows, the basic \work design allocates a new block and partitions the data between the original and new blocks by key order, as in a conventional B-Tree split. Unlike a B-Tree, which splits an individual page, \work splits a block that contains multiple pages, moving data from the original block to the new block. The basic design distributes the data evenly across the pages of the two blocks. It then updates the parent node to reflect the resulting key ranges of the original block and to reference the new block. If the parent overflows as a result, the split propagates recursively toward the root. We discuss how the optimized design handles block splits in Section~\ref{sec:dynamic_block}.

The root requires special handling because it must fit within a single page to preserve page-level index traversal. When the root overflows, \work allocates two new block nodes and partitions the root's data between them. It then creates a new single-page root that references the two new blocks, increasing the tree height.

\subsection{Logging and Recovery}
\label{sec:recovery}

\work is compatible with standard logging and recovery mechanisms for B-Trees~\cite{aries, btree_logging}. Before committing a write operation, \work appends a log record describing the operation and identifying the affected page to the write-ahead log (WAL).

Although \work groups multiple pages into a block, ordinary writes that do not trigger structural modification operations (SMOs) update individual pages. SMOs, in contrast, may involve multiple pages. 
However, SMOs only rearrange existing entries without modifying their contents and follow a deterministic procedure. Their log records therefore do not need to capture the entries themselves.
Instead, \work uses compact physiological logging, where each log record identifies the source and destination extents and describes the resulting page layout. 
Consequently, the log size for an SMO is independent of the amount of data moved.

During recovery, \work replays the log records on the affected pages for ordinary writes.
For SMOs, \work reconstructs the destination block from the intact source pages and reapplies the parent update.
As described in Section~\ref{sec:split}, an SMO writes modified pages to a newly allocated block on disk, preserving the source pages even if the SMO is interrupted.
The same approach applies to the other SMOs we introduce in Sections~\ref{sec:dynamic_block} and~\ref{sec:adaptive_redistribution}.

\subsection{Limitations of the Basic Design}
\label{sec:limitation}
Although pointer coalescing substantially reduces pointer storage overhead, the basic \work design faces two challenges in space utilization. 
Both arise from the root cause that an overflow in a single page triggers a structural change to the entire block containing the page, even though only that page is directly affected.

First, splitting a block increases the overall index footprint. Because each block represents a region of $k$ contiguous pages, allocating a new block requires reserving space for another $k$ pages, amounting to 128~KB in our setting ($k=32$). Even if approximately half of the original block's data is moved to the new block, the two blocks collectively have roughly one block's worth of unused capacity immediately after the split. This capacity is gradually consumed as subsequent insertions fill the available space.

Second, splitting a block in response to a page overflow does not ensure balanced space utilization across its pages. This is particularly problematic for workloads with skewed key distributions. For example, in time-series workloads, monotonically increasing timestamp keys create insertion hotspots in the rightmost pages~\cite{blinkhash}. New keys continue to accumulate primarily in these pages, while other pages may retain substantial unused capacity. Therefore, the block may split subsequently even when most of its pages still have sufficient space to accommodate additional keys.



\section{Optimizations}
\label{sec:optimization}
We introduce two optimization techniques, \textit{dynamic block sizing} and \textit{adaptive redistribution}, to address the space-utilization challenges of the basic \work design described in Section~\ref{sec:limitation}. 

\subsection{Dynamic Block Sizing}
\label{sec:dynamic_block}
Unlike a conventional B-Tree, whose node occupies a single physical page, \work allows a node to span multiple contiguous pages. We exploit this flexibility by dynamically adjusting the size of blocks to their current data volume. Rather than allocating a fixed number of pages for every block, \work starts with a small block and expands it incrementally as needed, allowing allocated space to better match its current data volume.

\subsubsection{Changes to the Basic Operations}
Adopting dynamic block sizing leaves non-SMOs, including lookup, scan, and insert, unchanged. It modifies the block split operation and introduces a new SMO, block growth, as described below.

\noindent\textbf{Block split.}
When a block splits, \work allocates a small block containing only a few pages (e.g., 4 pages), rather than a full-size block of 32 pages. This reduces upfront space allocation and the amount of data moved to the new block, helping both blocks maintain reasonable occupancy. The new block grows independently as subsequent insertions fall within its key range.

\begin{table}[t]
    \centering
    \caption{Block growth with a maximum block size of 32 pages.}
    \label{tab:block_growth}
    \small
    \begin{tabular}{c|c|c|c}
        \toprule
        \textbf{Step} & \textbf{Growth factor} & \textbf{Pages} & \textbf{Utilization after growth} \\
        \hhline{-|-|-|-}
        1 & \multirow{2}{*}{2$\times$}    & 1 $\rightarrow$ 2   & 50\%        \\
        2 &                               & 2 $\rightarrow$ 4   & $\sim$45\%  \\
        \hline
        3 & \multirow{4}{*}{1.5$\times$}  & 4 $\rightarrow$ 6   & $\sim$60\%  \\
        4 &                               & 6 $\rightarrow$ 9   & $\sim$60\%  \\
        5 &                               & 9 $\rightarrow$ 14  & $\sim$58\%  \\
        6 &                               & 14 $\rightarrow$ 21 & $\sim$60\%  \\
        \hline
        7 & \multirow{2}{*}{1.25$\times$} & 21 $\rightarrow$ 27 & $\sim$70\%  \\
        8 &                               & 27 $\rightarrow$ 32 & $\sim$76\%  \\
        \bottomrule
    \end{tabular}\vspace{0.01in}
\end{table}

\noindent\textbf{Block growth.}
Because a newly split block starts small, a page overflow does not necessarily trigger another block split. Instead, \work first attempts to grow the block by allocating additional contiguous pages. The growth factor adapts to the current block size. As shown in Table~\ref{tab:block_growth}, small blocks double in size, as adding a few pages is inexpensive and reduces the frequency of growth operations. As a block approaches the configured page limit (e.g., 32 pages), the growth factor decreases to 1.5$\times$ and then 1.25$\times$ to avoid excessive allocation for larger blocks. This adaptive growth strategy maintains high block utilization while limiting allocation overhead. After growth, \work redistributes the block's data evenly across the expanded set of pages.

Once a block reaches the page limit, a subsequent page overflow triggers a block split, which allocates a new small block as described above, rather than growing the original block further. We evaluate the impact of block size on performance in Section~\ref{sec:eval:blocksize}.

\subsubsection{Block Reclamation}
\label{sec:block_reclamation}
Dynamic block sizing introduces variable-sized allocations. After a block split or growth, the previous block allocation becomes obsolete. Without a reclamation mechanism, repeated structural modifications can substantially increase the index footprint and fragment available space.

To address this problem, we develop a lightweight allocator that recycles obsolete blocks during subsequent allocation requests. It maintains a vector of free lists, one for each possible block size. When a split or growth operation requests a new block of $m$ pages, the allocator first checks the corresponding free list and reuses an available block if one exists. If the list is empty, it falls back to a fresh allocation. By reusing obsolete allocations, the allocator reduces the need for additional space and helps limit fragmentation.

To ensure data consistency and recovery correctness, \work delays reclaiming obsolete blocks until the corresponding operations have completed and the new blocks have been written to disk. This prevents blocks from being recycled while they may still be referenced by ongoing operations or needed for recovery.

\subsection{Adaptive Redistribution}
\label{sec:adaptive_redistribution}
\begin{figure}[!t]
    \centering
    \begin{subfigure}{0.85\linewidth}
        \includegraphics[width=\linewidth]{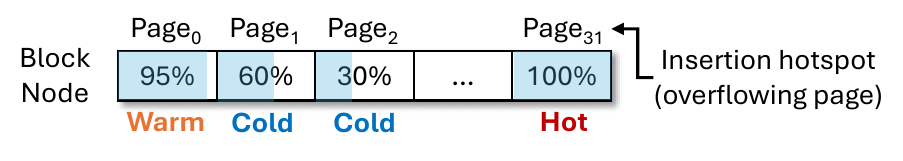}
        \caption{Before redistribution.}\vspace{0.1in}
        \label{fig:redistribution_before}
    \end{subfigure}
    \medskip
    \begin{subfigure}{0.48\linewidth}
        \includegraphics[width=\linewidth]{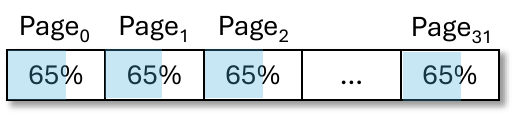}
        \caption{Uniform redistribution.}
        \label{fig:redistribution_fair}
    \end{subfigure}
    \hfill
    \begin{subfigure}{0.48\linewidth}
        \includegraphics[width=\linewidth]{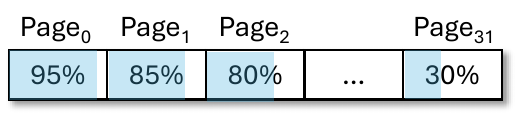}
        \caption{Adaptive redistribution.}
        \label{fig:redistribution_adaptive}
    \end{subfigure}
    \caption{Redistribution in \work.}
    \label{fig:redistribution_policies}
\end{figure}

Dynamic block sizing reduces the space overhead of block allocation, but it does not eliminate uneven page utilization within a block. As shown in Figure~\ref{fig:redistribution_policies}\subref{fig:redistribution_before}, a block may need to split when a single page overflows, even if other pages in the block still have substantial unused capacity.

A straightforward approach is to redistribute data uniformly across all pages when block utilization falls below a specified threshold. As shown in Figure~\ref{fig:redistribution_policies}\subref{fig:redistribution_fair}, this gives each page a similar share of the available space. However, uniform redistribution can be suboptimal under skewed insertion patterns. For example, in time-series workloads with monotonically increasing keys, insertions concentrate on the rightmost pages, while earlier pages retain unused capacity. As a result, uniform redistribution fails to provide sufficient space for the pages receiving most of the insertions, leading to repeated overflows and unnecessary data movement.

We address this problem with \textit{adaptive redistribution}, which adjusts page occupancy according to insertion locality within a block. The overflowing page is designated as the \textit{hot page}. Among the remaining pages, those whose occupancy meets or exceeds the utilization threshold (e.g., 80\%) are classified \textit{warm pages}. Since these pages are already sufficiently utilized, they are initially excluded from redistribution candidates to avoid unnecessary data movement. The remaining pages, whose occupancy is below the threshold, are classified as \textit{cold pages}. 

Adaptive redistribution directs available space toward the hot page by adjusting the occupancy of cold pages. As shown in Figure~\ref{fig:redistribution_policies}\subref{fig:redistribution_adaptive}, warm pages remain untouched. For each cold page, \work computes a target occupancy that packs data toward the page's capacity. Rather than immediately moving all data to reach this target, it moves only a fraction of the required amount, smoothing data movement across successive redistribution operations. The capacity freed by the cold pages then becomes the hot page's new allowance, providing additional room for future insertions. If the cold pages cannot provide enough capacity, adaptive redistribution falls back to spilling the remainder into warm pages.
  
By directing available capacity toward pages more likely to receive future insertions, adaptive redistribution defers block growth and splitting so that blocks reach higher utilization before restructuring. Although particularly effective for monotonically increasing keys, the technique is not limited to time-series workloads. For workloads without such locality, the hot page varies across distributions, and adaptive redistribution acts as a dense-packing policy that compacts cold pages and reclaims their free space without depending on the order of insertions. 
We study the effectiveness of our redistribution policy in Section~\ref{sec:eval:redistribution}.

\section{Evaluation}
\label{sec:evaluation}
We conduct a comprehensive evaluation of \work
to assess its effectiveness and performance across various workloads and settings. We first describe our experimental setup, benchmarking datasets, and workloads, followed by the details of index baselines. We then evaluate the performance of \work when stored on disk and when cached in memory. Next, we investigate the impact of design choices in \work. Finally, we evaluate the effects of applying key compression techniques to \work.

\subsection{Experimental Setup}
\label{sec:eval:setup}
\subsubsection{Hardware Configuration}
We conduct all experiments on a CloudLab~\cite{cloudlab} machine with the c220g1 instance type. 
The machine is equipped with an Intel Xeon E5-2630 v3 processor, 128~GB of DRAM, and a 512~GB SSD.

\subsubsection{Datasets}
\label{sec:eval:dataset}
We use four datasets adopted from prior index studies:
(1) \textbf{TS}~\cite{blinkhash, surf2018, openbwtree2018}, a time-series dataset consisting of monotonically increasing timestamps that model data arrivals from distributed sensors;
(2) \textbf{Book}~\cite{learnedindex_benchmark, index_study, sosd}, which contains book-sale popularity values from Amazon;
(3) \textbf{FB}~\cite{learnedindex_benchmark, index_study, sosd}, which samples Facebook user IDs distributed across the numeric key space; and
(4) \textbf{OSM}~\cite{alex, learnedindex_benchmark, sosd}, which contains cell IDs encoding spatial locations from OpenStreetMap.
All datasets use 64-bit integer keys, with each key associated with a randomly generated 8-byte payload.

\subsubsection{Workloads}
\label{sec:eval:workload}
For each experiment, we first bulk-load 50 million key-value records into each index and then evaluate its performance under four workloads:
(1) \textbf{Read}, which performs point lookups for specified keys;
(2) \textbf{Scan}, which retrieves a contiguous range of 10,000 records;
(3) \textbf{Write}, which inserts new records into the index; and
(4) \textbf{Balanced}, which combines all three operations, comprising 40\% of lookups, 30\% of scans, and 30\% of insertions. 

To further investigate the effects of sustained index growth, we additionally insert 50 million records into each bulk-loaded index and repeat the same four workloads. 
This experiment allows us to assess how accumulated insertions over time affect index performance and maintenance.

\subsection{Comparisons}
\label{sec:eval:comparison}
We compare \work against five index designs, including a B-Tree and four learned indexes.
We first evaluate all indexes without key compression. We then enable key compression and evaluate its impact on index performance.
\begin{itemize}[leftmargin=*]
    \item\noindent\textbf{B-Tree}~\cite{btree1979} is a conventional B-Tree that links adjacent leaf nodes through sibling pointers to support efficient scans. We implement \work on top of this B-Tree baseline to ensure a fair performance comparison.
    \item\noindent\textbf{PGM}~\cite{pgm} is a learned index that approximates the mapping from keys to their positions using a hierarchy of piecewise-linear models. Following previous studies~\cite{index_study, disk_learnedinex, pgm}, we adopt a log-structured merge (LSM) style deployment of PGM to support dynamic insertion.
    \item\noindent\textbf{FITing-Tree}~\cite{fitingtree} is a hybrid index that combines linear models in the data layer with conventional B-Tree nodes in the search layer. It partitions data into segments and constructs a linear model for each segment. Each model satisfies a specified prediction-error bound, and a local search corrects the predicted position to locate the target key.
    \item\noindent\textbf{ALEX}~\cite{alex} is a dynamic learned index that organizes linear models over gapped arrays. It adapts to workload changes by modifying its model structure and data layout through node expansion and splitting to accommodate insertions.
    \item\noindent\textbf{LIPP}~\cite{lipp} is a dynamic learned index that recursively organizes learned models to predict key positions. It handles prediction collisions by creating additional child nodes while supporting dynamic insertions.
\end{itemize}

The learned indexes were originally designed for main-memory workloads. 
Following a prior study~\cite{index_study} that adapts these designs for disk-based evaluation, 
we use the study's open-source implementations of the learned indexes to provide a consistent basis for comparison. For the B-Tree, we adopt the implementation from~\cite{blinkhash, openbwtree2018}.

\begin{figure}[t]
    \centering
    \includegraphics[width=0.9\linewidth]{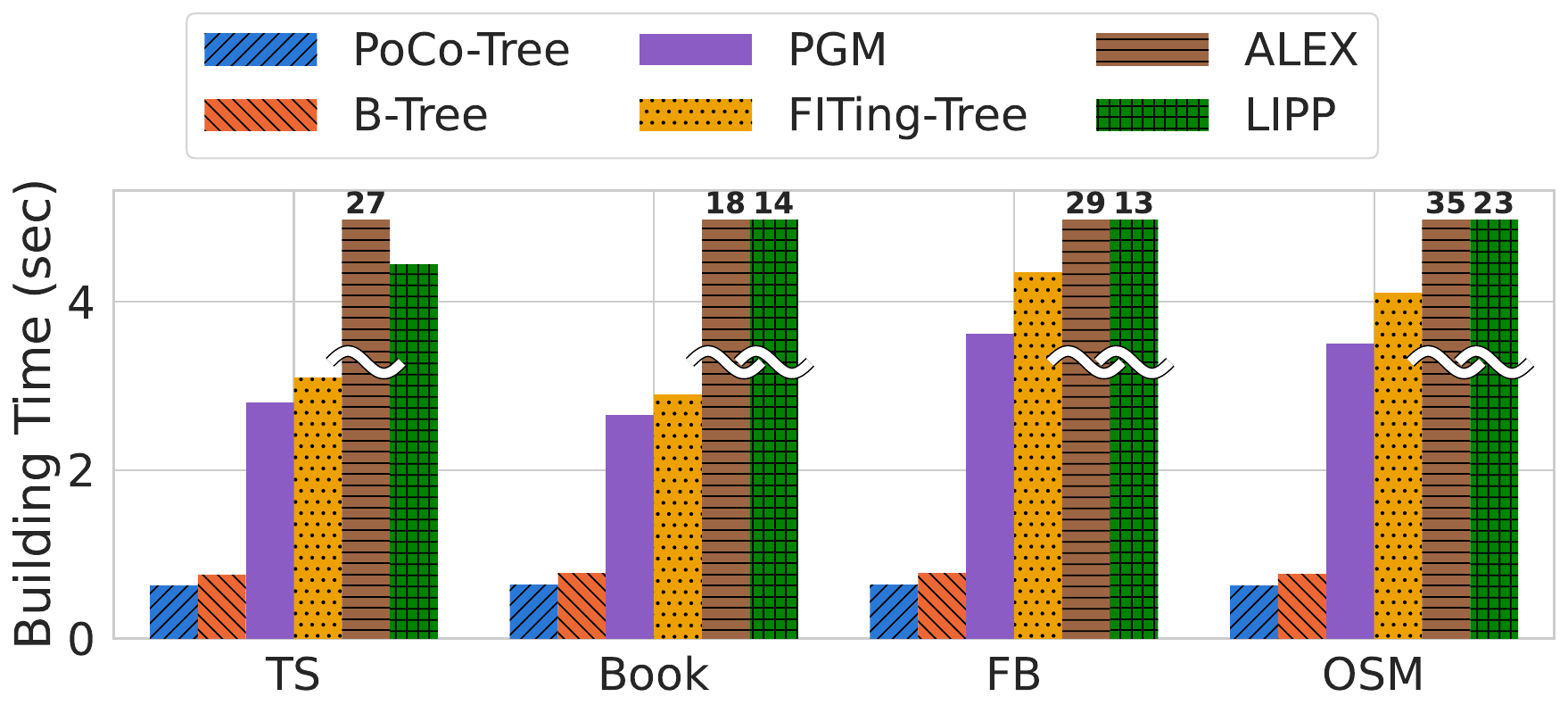}
    \caption{Bulk-loading time of indexes.}
    \label{fig:bulkload_time}
\end{figure}


\subsection{Performance of Disk-Resident Indexes}
\label{sec:eval:disk_resident}
We first evaluate the performance of the indexes when their structures reside on disk.

\subsubsection{Bulk-loading}
Figure~\ref{fig:bulkload_time} reports the time taken to build each index across the four datasets.
The construction times of \work and B-Tree remain stable across datasets, while those of learned indexes vary with the key distributions.

Among all indexes, \work achieves the shortest building time as its block-based node organization enables larger I/O requests, reducing overall I/O overhead.
B-Tree incurs slightly higher construction time because it performs page-level I/O. 
PGM and FITing-Tree exhibit moderate times due to the overhead of building data segments and linear models. 
ALEX and LIPP require the longest construction times because their gapped-array layouts involve additional data movement and I/Os to reserve space for future insertions.

\subsubsection{Performance After Bulk-Loading}
\label{sec:eval:perf_before_insertion}

We now evaluate the performance of the indexes after bulk-loading.

\noindent\textbf{Footprint.}
Since key-value records account for most of the index footprint, we break down the footprint into leaf and non-leaf components, where the leaf component includes key-value data and the non-leaf component includes structural data such as fence keys, linear models, and pointers to child pages.

\begin{figure}[t]
    \centering
    \includegraphics[width=0.98\linewidth]{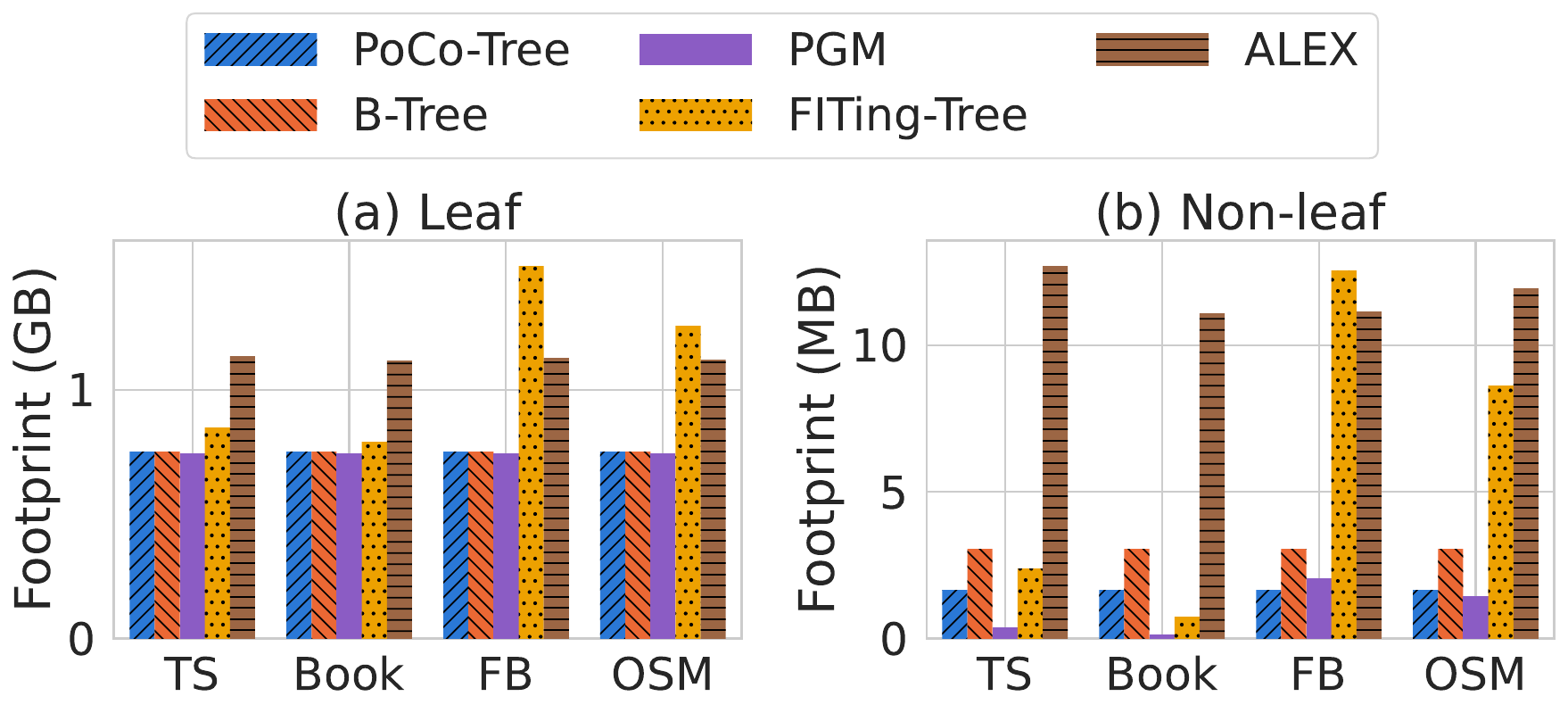}
    \caption{Index footprint after bulk-loading.}\vspace{0.06in}
    \label{fig:footprint_before_insertion}
\end{figure}

Figure~\ref{fig:footprint_before_insertion} shows the footprint breakdown across the four datasets. We do not include LIPP's results in the figure because it does not distinguish between leaf and non-leaf nodes. A LIPP node can contain both key-value records and pointers to child nodes. Instead, we report its aggregate footprint (and its footprint relative to \work). Across the four datasets, LIPP consumes 1.96 (2.61$\times$), 5.34 (7.12$\times$), 5.88 (7.85$\times$), and 9.59~GB (12.79$\times$), respectively.

\work, B-Tree, and PGM have comparable leaf footprints because they keep their leaf nodes compact after bulk loading. While PGM achieves the smallest non-leaf footprint through its lightweight models, \work consumes less space than B-Tree, demonstrating the storage savings from pointer coalescing.
Note that \work's result is obtained without key compression; we evaluate its impact on the footprint in Section~\ref{sec:eval:perf_compression}.
ALEX and LIPP incur large footprints because they reserve empty space for future insertions. In particular, LIPP consumes substantially more space due to its design principle of guaranteeing precise predictions, which requires recursive node expansions and pushdowns to resolve prediction collisions.

\begin{figure}[t]
    \centering
    \includegraphics[width=0.98\linewidth]{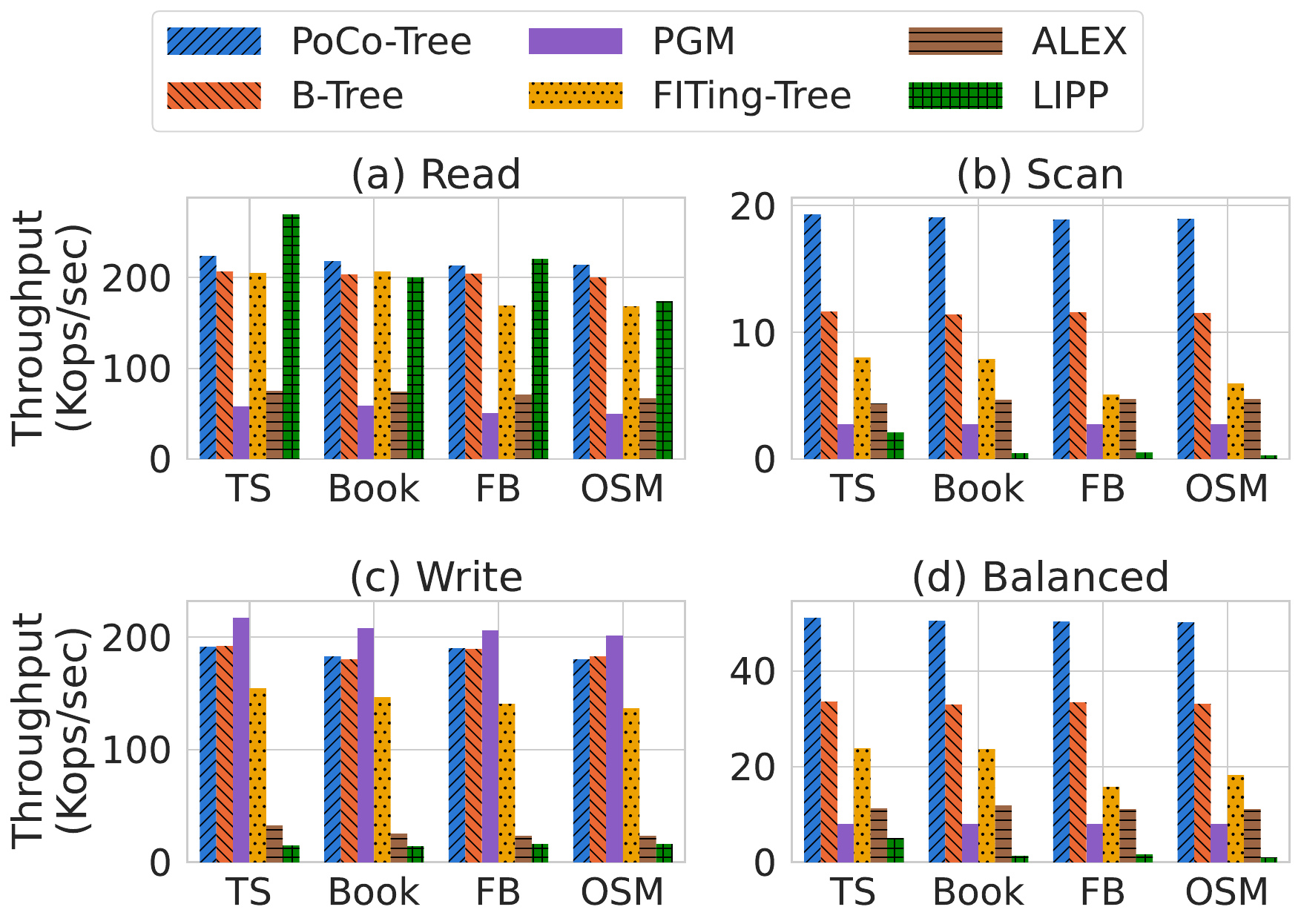}
    \caption{Throughput of indexes under different workloads after bulk-loading.}
    \label{fig:index_throughput_before_insertion}
\end{figure}

\begin{figure}[t]
    \centering
    \includegraphics[width=0.98\linewidth]{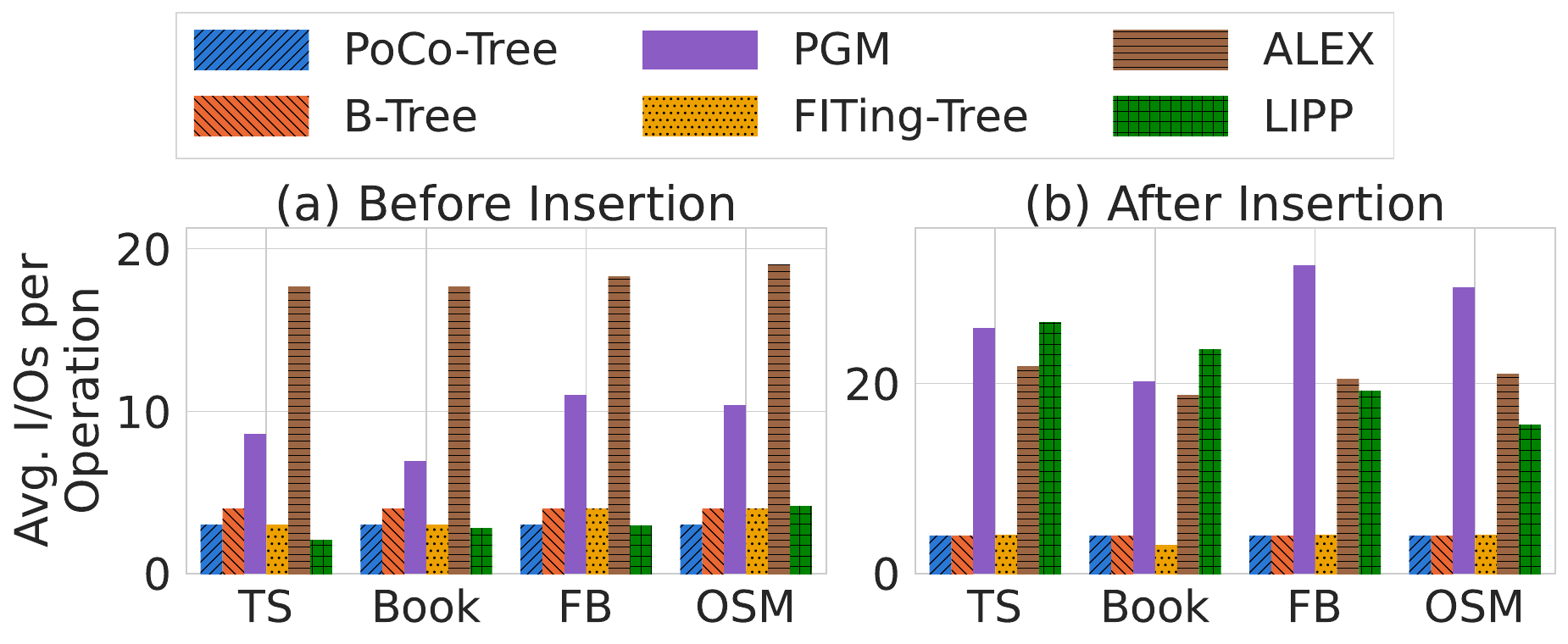}
    \caption{I/O statistics of indexes under the Read workload}
    \label{fig:io_stats}
\end{figure}

\noindent\textbf{Read performance.}
Figure~\ref{fig:index_throughput_before_insertion}(a) and \ref{fig:io_stats}(a) show the throughput of each index and the number of disk I/Os per lookup operation, respectively, under the Read workload.
While \work and B-Tree maintain stable performance across different datasets, \work generally shows higher throughput. Pointer coalescing reduces pointer storage overhead, allowing \work to accommodate more keys per page. As a result, \work achieves a tree height of three, compared with four for B-Tree, reducing the number of I/Os required for index traversal.

In contrast, the learned indexes exhibit varying performance depending on how well their models capture the key distributions. In particular, LIPP performs well on TS and FB datasets, where keys are approximately linear. However, its performance degrades on Book and OSM, where outliers make accurate prediction more challenging. PGM and ALEX show lower throughput because they require more page accesses to locate a search key.

\noindent\textbf{Scan performance.}
Figure~\ref{fig:index_throughput_before_insertion}(b) shows the throughput of indexes under the Scan workload.
\work outperforms the other indexes as its block-based node organization allows it to fetch multiple leaf pages in a single I/O request, as discussed in Section~\ref{sec:operation}.
B-Tree achieves higher throughput than the learned indexes via its sequential leaf-node traversal using sibling pointers. 
The learned indexes incur substantial traversal overhead when locating subsequent keys because their data organizations require accessing segments across multiple levels and traversing nodes at different depths.

\noindent\textbf{Write performance.}
Figure~\ref{fig:index_throughput_before_insertion}(c) shows the throughput of the indexes under the Write workload.
PGM achieves the highest throughput because its LSM-style organization prioritizes write performance at the expense of read performance, absorbing arbitrary insertions into its upper levels.
\work and B-Tree show comparable performance.
ALEX and LIPP exhibit the lowest write throughput despite supporting dynamic insertions.
Write collisions in those indexes trigger node expansions, splits, and model rebuilding.

\noindent\textbf{Balanced performance.}
Figure~\ref{fig:index_throughput_before_insertion}(d) shows the performance under the Balanced workload, which combines point lookups, scans, and insertions. 
\work achieves the highest throughput, as the overall performance is dominated by 30\% of scans. The learned indexes perform less effectively under this mixed workload because online insertions trigger frequent structural modifications and model rebuilding, increasing maintenance overhead and degrading lookup and scan performance.

\subsubsection{Performance After Additional Insertions}
\label{sec:eval:perf_after_insertion}
We now repeat the same set of experiments after inserting additional 50 million records into each bulk-loaded index. 
This experiment evaluates how sustained index growth affects overall performance under different workloads.

\begin{figure}[t]
    \centering
    \includegraphics[width=0.98\linewidth]{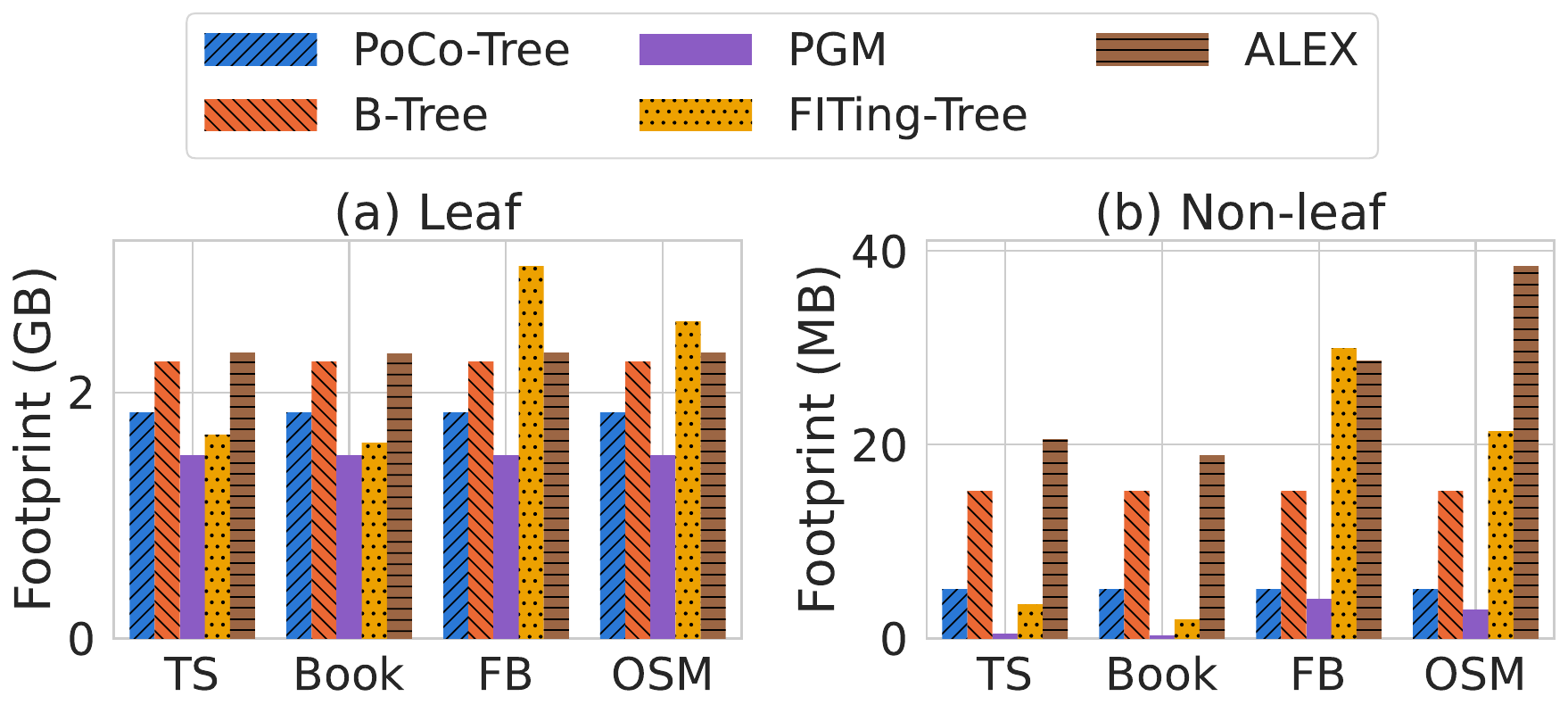}
    \caption{Index footprint after additional insertions.}\vspace{0.06in}
    \label{fig:footprint_after_insertion}
\end{figure}

\noindent\textbf{Footprint.}
Figure~\ref{fig:footprint_after_insertion} shows the footprint breakdown of the indexes after additional insertions. We do not include LIPP's footprint breakdown in the figure because its nodes can contain both key-value records and pointers to child nodes, as discussed in Section~\ref{sec:eval:perf_before_insertion}. Instead, we report its aggregate footprint (and its footprint relative to \work). Across the four datasets, LIPP consumes 4.05 (2.2$\times$), 10.7 (5.81$\times$), 11.78 (6.4$\times$), and 18.43~GB (10.02$\times$), respectively.

\begin{figure}[t]
    \centering
    \includegraphics[width=0.98\linewidth]{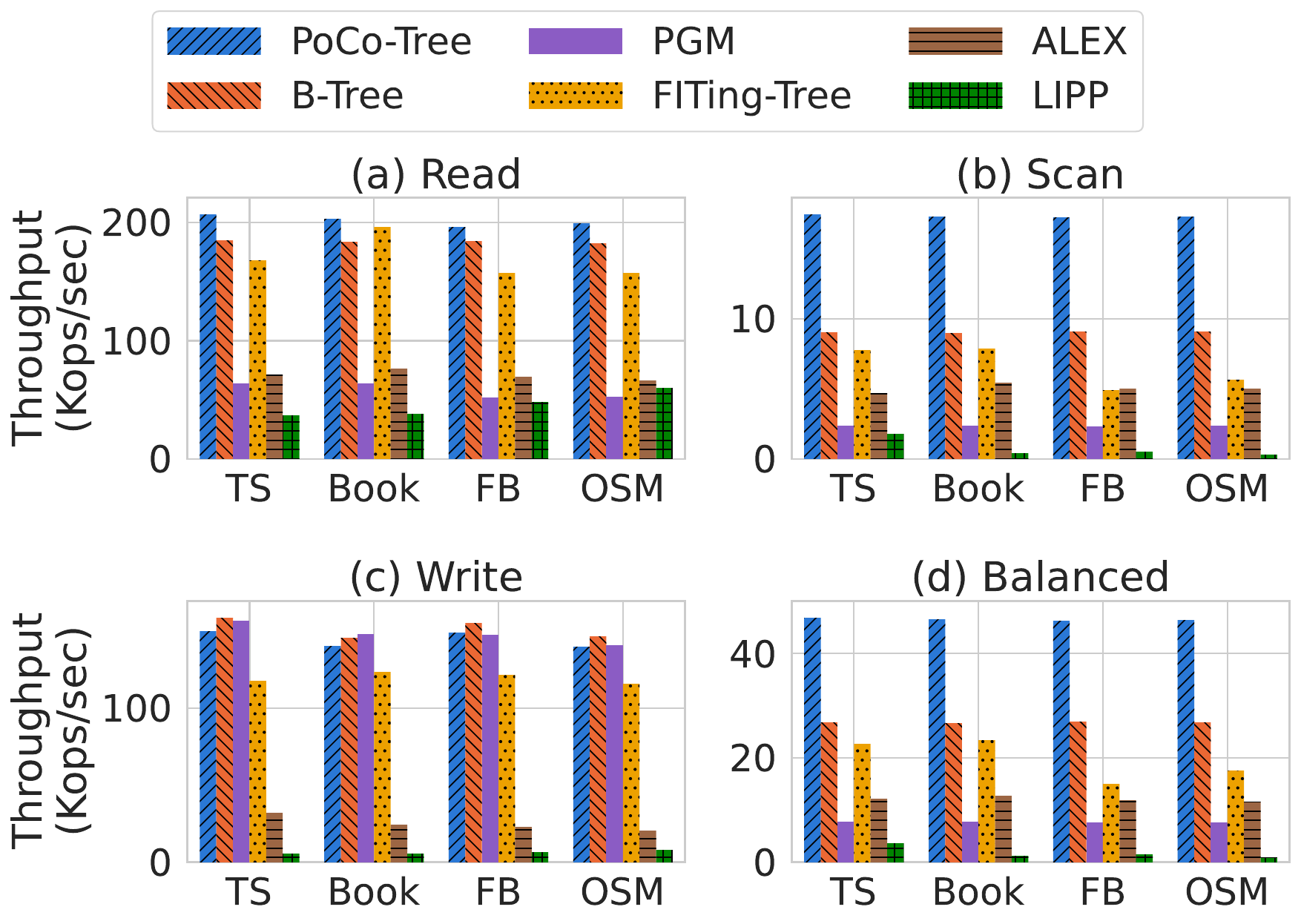}
    \caption{Throughput of indexes under different workloads after additional insertions.}
    \label{fig:index_throughput_after_insertion}
\end{figure}

PGM continues to achieve the smallest footprint for both leaf and non-leaf components. Its LSM-style architecture frequently restructures existing segments by merging them with newly created segments at each level, helping it maintain high space utilization.
The footprint gap between \work and B-Tree widens compared to the results before the insertions.
Pointer coalescing in \work continues to reduce the structural storage overhead, while dynamic block sizing and adaptive redistribution further help \work maintain high space utilization.
In contrast, B-Tree incurs additional storage overhead due to page splits, which may leave those pages partially filled.
Although both ALEX and LIPP employ gapped arrays to accommodate insertions, LIPP incurs a particularly large footprint.
LIPP creates new child nodes upon write collisions, whereas ALEX can partially absorb those collisions without structural modifications that fall within prediction-error bounds.

\begin{figure}[t]
    \centering
    \includegraphics[width=0.98\linewidth]{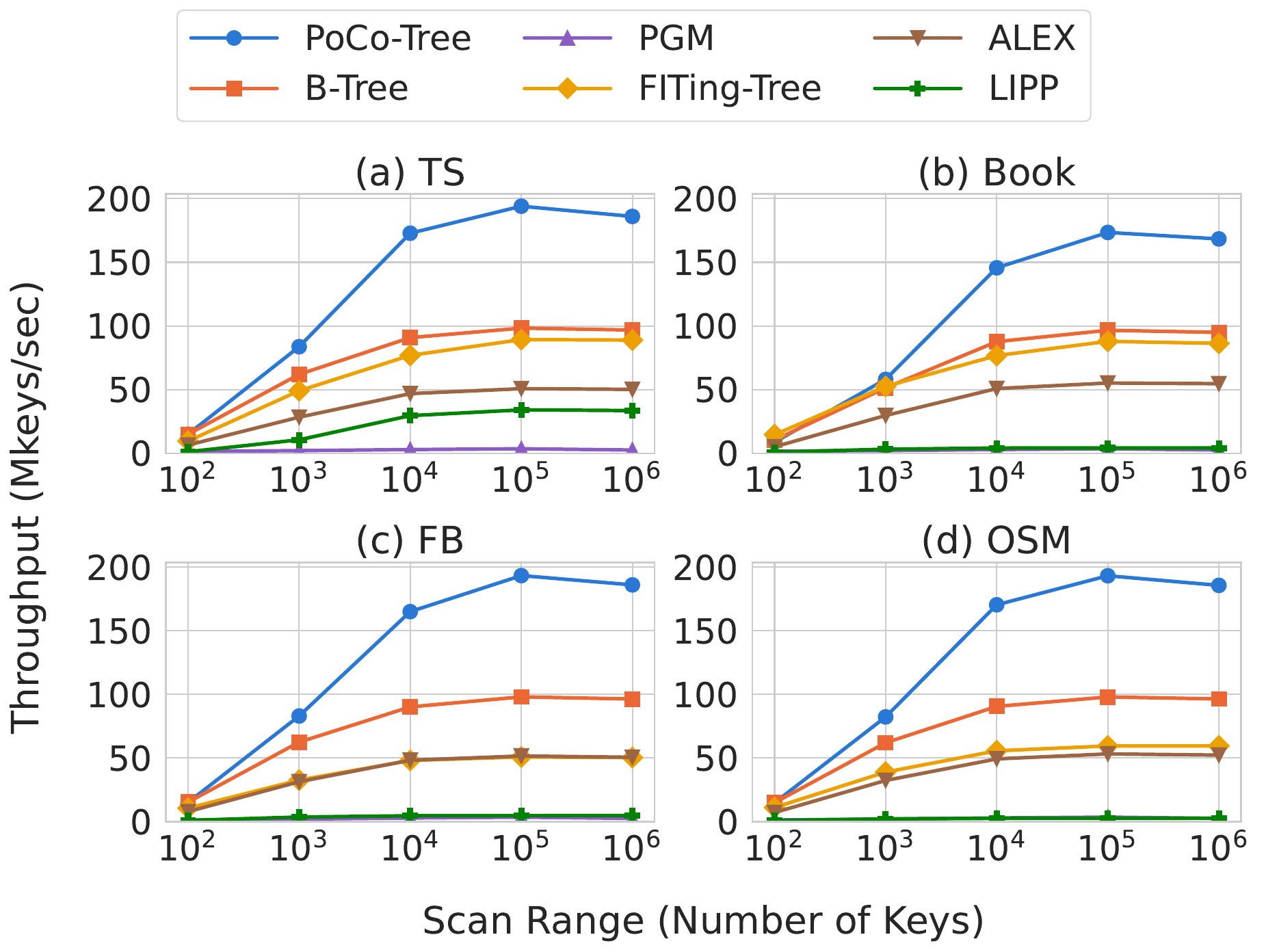}
    \caption{Scan sensitivity of indexes with a varying number of key ranges.}
    \label{fig:scan_sensitivity}
\end{figure}

\noindent\textbf{Index performance.}
Figure~\ref{fig:index_throughput_after_insertion} shows the throughput of indexes under the four workloads after additional insertions. 
\work, B-Tree, and FITing-Tree maintain good performance, whereas PGM and LIPP exhibit substantial performance degradation compared to their respective results before the insertions.

The performance gap between \work and B-Tree widens under the Scan and Balanced workloads. B-Tree's page splits caused by the insertions reduce data density in its nodes, limiting the amount of useful data retrieved per I/O. In contrast, \work maintains high block and page utilization through dynamic block sizing and adaptive redistribution, respectively, sustaining its scan efficiency even after additional insertions.

For PGM, the LSM-style organization enables high throughput under the Write workload. 
However, successive insertions increase the number of index levels that must be accessed to locate keys, degrading its performance under the other workloads.
LIPP also incurs substantial structural overhead as write collisions create additional child nodes.
These structural costs in both indexes are reflected in their increased I/O counts, as shown in Figure~\ref{fig:io_stats}(b).

\subsection{Scan Sensitivity}
\label{sec:eval:scan_sensitivity}

We further investigate scan efficiency by varying the scan range from 0.0001\% to 10\% of each dataset.
Figure~\ref{fig:scan_sensitivity} shows the scan throughput of the indexes across the different datasets.

The throughput of all indexes except PGM and LIPP increases with the scan range.
\work achieves the highest scalability as its block-based organization allows it to fetch multiple contiguous pages in a single I/O request.
As the scan range increases, \work can amortize the overhead of issuing I/O requests across more pages, improving I/O efficiency and overall throughput.
In contrast, the other indexes require separate I/O requests to fetch individual pages, limiting their ability to exploit spatial locality.
In particular, PGM and LIPP exhibit limited throughput improvements because scanning a larger range requires accessing more nodes at varying depths to collect the additional keys.

\begin{figure}[t]
    \centering
    \includegraphics[width=0.98\linewidth]{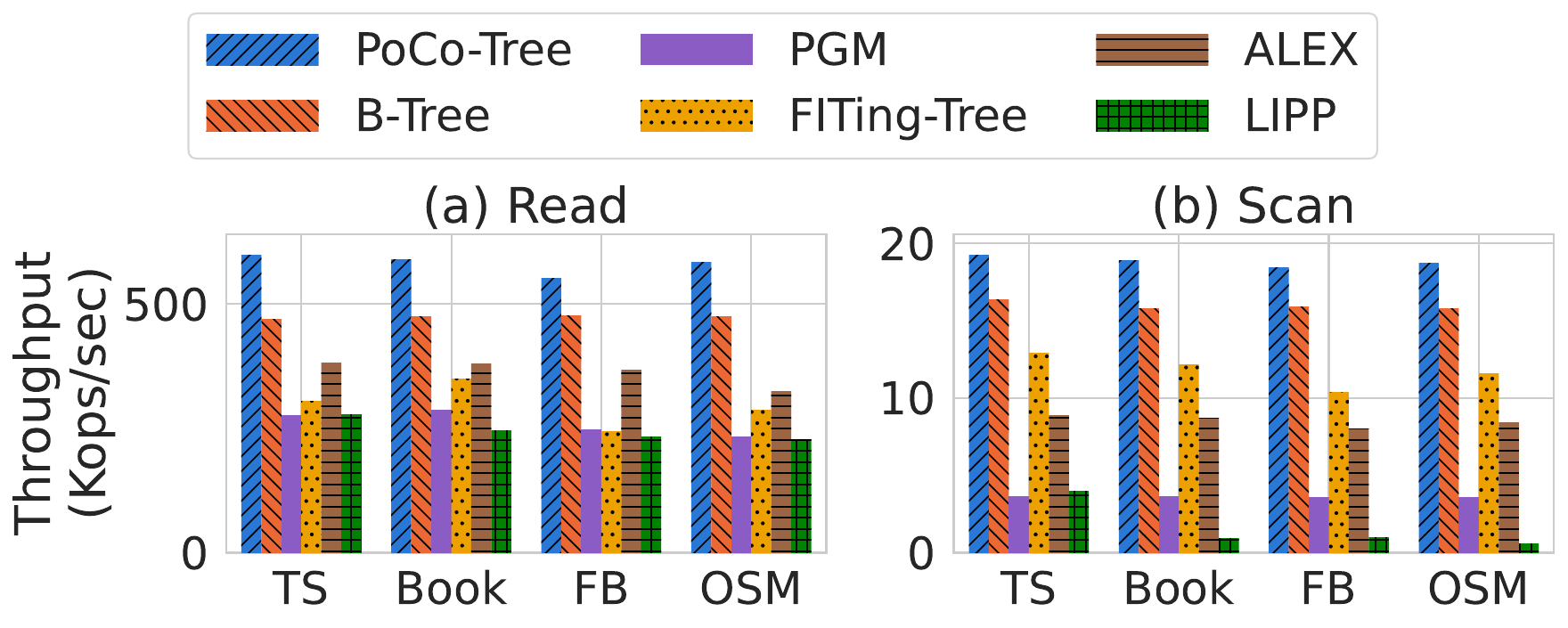}
    \caption{Throughput of indexes with in-memory caching.}\vspace{0.06in}
    \label{fig:throughput_caching}
\end{figure}

\subsection{Performance Effects of In-Memory Caching}
\label{sec:eval:perf_caching}

In this experiment, we implement a buffer pool to evaluate the performance of the indexes when disk pages are cached in memory.
We configure the buffer pool with sufficiently large capacity and cache all index nodes across the evaluated indexes to assess their performance under fully cached conditions.

Figure~\ref{fig:throughput_caching} shows the throughput of the indexes under the Read and Scan workloads.
\work continues to outperform the other indexes, although the performance gap becomes smaller compared with disk-resident setting because index operations can access cached pages directly from memory without incurring disk I/Os.
The improvement is particularly notable for learned indexes, which generally have greater index depths than B-Tree variants.
However, PGM and LIPP still exhibit low scan throughput as they must traverse multiple levels to collect subsequent keys in sorted order.

\begin{figure}[t]
    \centering
    \includegraphics[width=0.98\linewidth]{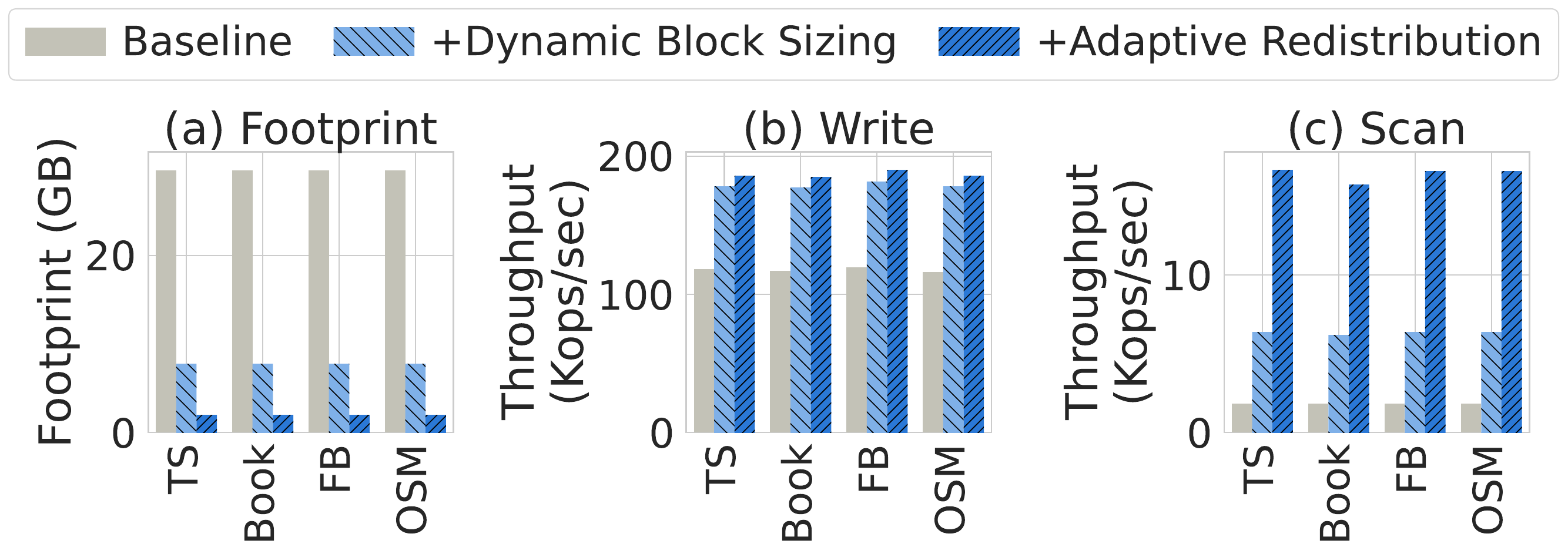}
    \caption{Factor analysis of \work.}
    \label{fig:factor_analysis}
\end{figure}

\subsection{Analysis of Design Choices}
\label{sec:eval:design_choices}

We now evaluate the design choices in \work to understand their individual contributions and identify effective configurations.

\subsubsection{Factor Analysis}
\label{sec:eval:factor_analysis}
We first conduct a factor analysis to assess the effects of individual optimizations. Starting with the baseline \work, we incrementally enable dynamic block sizing and adaptive redistribution.
Figure~\ref{fig:factor_analysis} shows the footprint and throughput of each configuration under the Write and Scan workloads.

\noindent\textbf{Baseline.}
The baseline \work incurs a large index footprint due to its fixed block sizes, as discussed in Section~\ref{sec:limitation}.
Since a page overflow triggers a full block split, the baseline design leaves many pages within the block underutilized under monotonic insertions.
This leads to rapid index growth, increasing its height and degrading both traversal performance and write throughput.
Scan throughput also suffers because keys are distributed across large, static leaf nodes, requiring more I/Os to retrieve subsequent records when many pages within each block remain underutilized.

\noindent\textbf{Dynamic block sizing.}
Enabling dynamic block sizing avoids unnecessary block splits by allowing each node to grow according to its current page occupancy. 
This optimization reduces the index footprint by $3.8\times$ and improves both write and scan throughput by $1.5\times$ and $3.5\times$, respectively, relative to the baseline. 
Write throughput improves as the tree height decreases from six to four in this workload. 
Scan throughput benefits from higher data density within leaf nodes, reducing the number of page accesses required to retrieve a range of records.

\noindent\textbf{Adaptive redistribution.}
Applying adaptive redistribution further improves page utilization within each block. 
It prevents a block from growing or splitting until all pages in the block satisfy the specified utilization condition. 
This optimization reduces the index footprint by a factor of $3.9\times$ compared with the dynamic-block-sizing configuration. 
Write throughput remains comparable, while scan throughput improves by $2.6\times$. 
This improvement results from higher page utilization within each block, which reduces the number of disk I/Os required to retrieve subsequent leaf pages.

\subsubsection{Analysis of Block Size}
\label{sec:eval:blocksize}
\begin{figure}[t]
    \centering
    \includegraphics[width=0.98\linewidth]{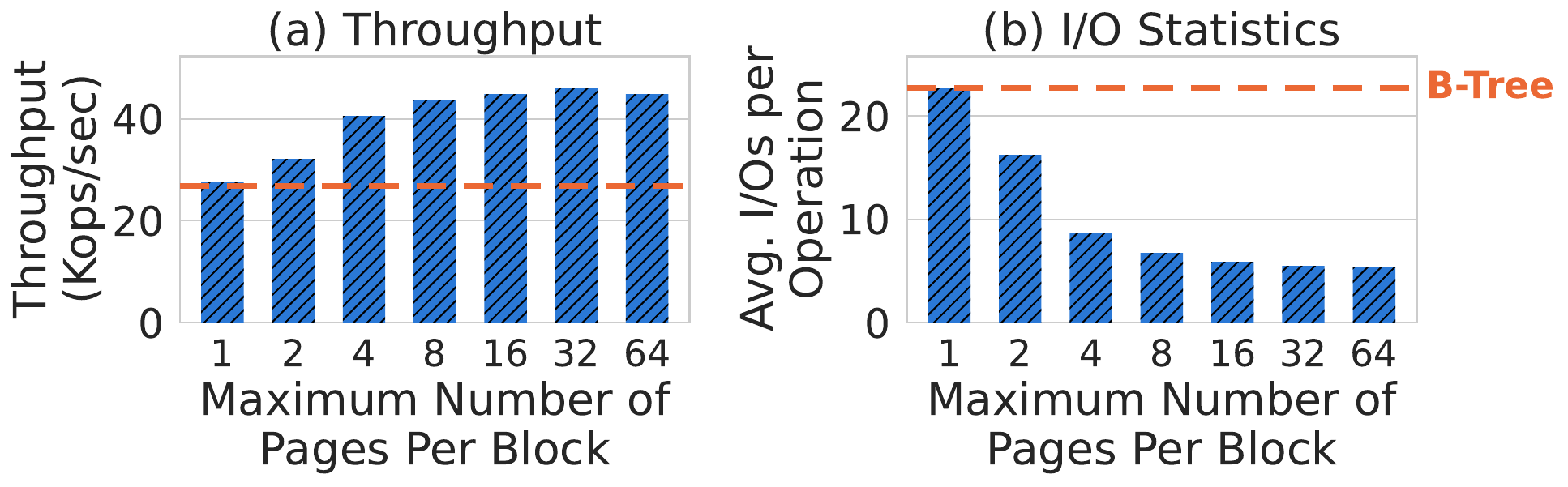}
    \caption{Performance of \work under the Balanced workload with varying block sizes on the TS dataset.}\vspace{0.06in}
    \label{fig:blocksize}
\end{figure}

We next investigate the impact of block size on the performance of \work to identify an effective configuration. We vary the maximum block size from 1 to 64 pages. 

Figure~\ref{fig:blocksize} reports the throughput and I/O statistics under the Balanced workload on the TS dataset. We use this workload to capture the overall performance impact because different block sizes exhibit similar performance trends under the Read and Write workloads. We also include the performance of B-Tree as a reference, represented by the orange line.

With a block size of one page, \work behaves the same as B-Tree, as each one-page block requires a separate pointer. As the block size increases, pointer coalescing becomes more effective, improving throughput and reducing I/O. The I/O savings primarily come from scan operations, which can fetch multiple contiguous pages within a block in a single request. Although larger block sizes continue to provide comparable benefits, a block size of 32 pages achieves the highest throughput. We therefore use 32 pages as the default block size.

\begin{table}[t]
    \centering
    \caption{Average number of SMOs per 1K insertions under different redistribution policies for \work on the TS dataset.}
    \label{tab:redistribution-smo}
    \small
    \begin{tabular}{c|ccc|c}
        \toprule
        \textbf{Configuration} & \textbf{Grow} & \textbf{Split} & \textbf{Redistribution} & \textbf{Total} \\
        \hhline{-|---|-}
        \multirow{3}{*}{}
          None     & 6.26 & 1.04 &  -- &  7.30 \\
          Uniform  & 1.09 & 0.18 & 11.78 & 13.05 \\
          Adaptive & 1.07 & 0.18 &  5.00 &  6.25 \\
        \bottomrule
    \end{tabular}
\end{table}

\subsubsection{Analysis of Redistribution Policy}
\label{sec:eval:redistribution}

We further evaluate the effectiveness of redistribution policies in \work.
We consider three configurations: no redistribution, uniform redistribution, and adaptive redistribution. As discussed in Section~\ref{sec:adaptive_redistribution}, uniform redistribution distributes data evenly across pages within a block. For each configuration, we measure the number of SMOs, including block growth, split, and redistribution, per 1K insertions. 

Table~\ref{tab:redistribution-smo} reports the SMO statistics of each configuration on the TS dataset under the Write workload. Both redistribution policies effectively reduce the frequency of block growth and split operations. However, the adaptive policy incurs substantially fewer redistribution operations than the uniform policy as insertions are concentrated on the rightmost pages. By adjusting page occupancy according to insertion locality, the adaptive policy avoids the frequent redistribution operations required by the uniform policy.

\subsection{Key Compression}
\label{sec:eval:perf_compression}

B-Tree-based indexes can reduce key storage overhead by applying compression techniques, as discussed in Sections~\ref{sec:btree} and~\ref{sec:pointer_coalescing}.
In this experiment, we evaluate two compression techniques, frame-of-reference (FOR) encoding with bit-packing (BP) and delta encoding (Delta) with bit-packing.

We focus on \work and B-Tree because key compression techniques are less directly applicable to learned indexes.
Learned indexes do not explicitly store keys in non-leaf nodes. Instead, they use linear models to approximate key positions.
Their leaf node structures also introduce design-specific challenges for key compression. For example, gapped arrays complicate compression due to non-contiguous entry layouts and the need to preserve precise positions. Similarly, segmentation-based designs treat segments that span multiple disk pages as a single structure, which requires additional page accesses for encoding and decoding.

\begin{figure}[t]
    \centering
    \includegraphics[width=0.98\linewidth]{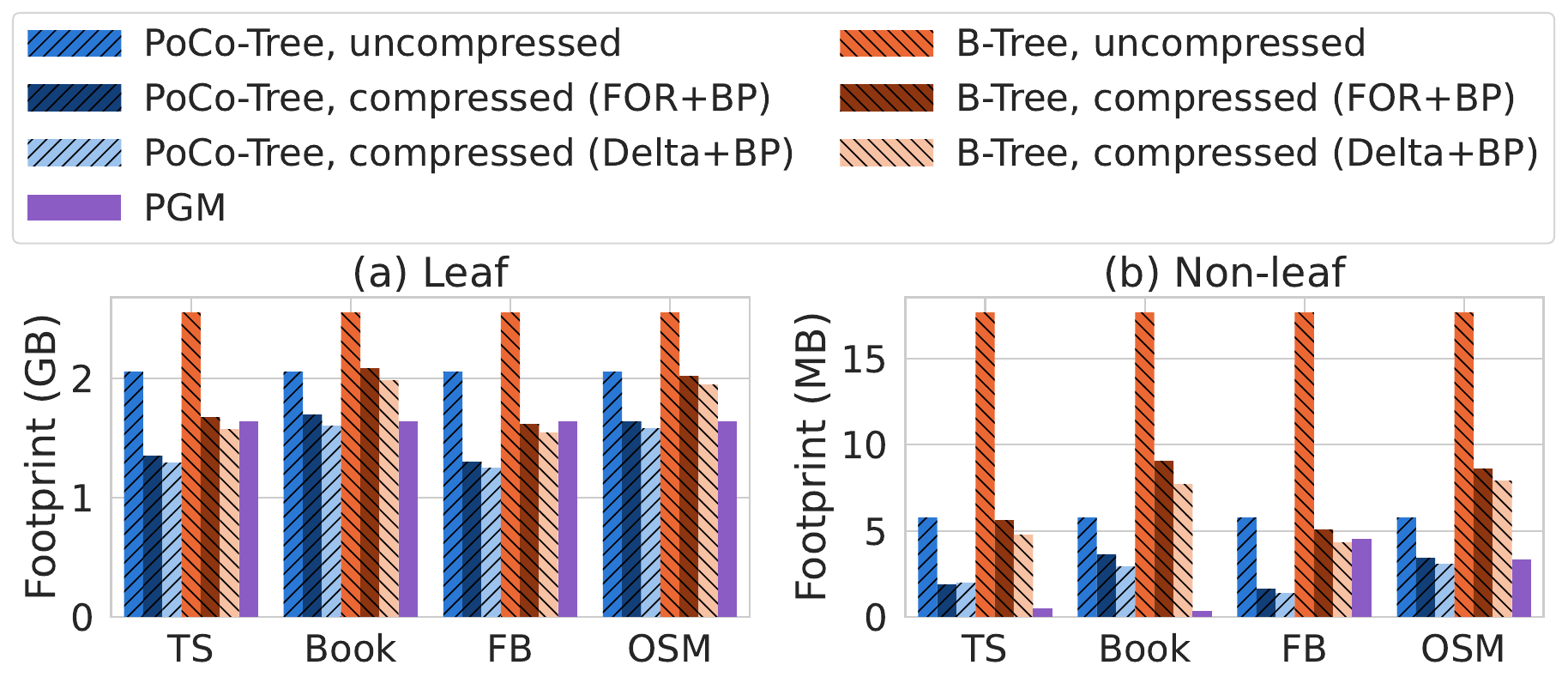}
    \caption{Footprint of indexes with key compression.}
    \label{fig:compression_footprint}
\end{figure}

\noindent\textbf{Footprint.}
Figure~\ref{fig:compression_footprint} shows the footprint breakdown of the leaf and non-leaf nodes for both uncompressed and compressed indexes, with the latter using FOR encoding with bit-packing and delta encoding with bit-packing.
For uncompressed indexes, we include the results of \work and B-Tree to enable direct comparisons with their compressed counterparts, as well as PGM, which consistently achieved the smallest index footprint in our previous experiments, as a reference.

Key compression effectively reduces the index footprint of both \work and B-Tree, with the two compression schemes achieving comparable results.
Compressed \work consumes substantially less space than compressed B-Tree in both leaf and non-leaf nodes. This is because \work reduces both key and pointer storage overhead through key compression and pointer coalescing, respectively, whereas B-Tree reduces only key storage overhead while retaining a separate pointer for each child page.
In particular, under the TS and FB datasets, where keys are highly amenable to compression, compressed \work achieves smaller index footprints than PGM.


\begin{table}[t]
    \centering
    \caption{Average number of keys in non-leaf pages under different compression configurations.}
    \label{tab:keys_per_nonleaf}
    \small
    \begin{tabular}{l|cccc}
        \toprule
        \diagbox[width=1.7in, height=0.2in]{\textbf{Index}}{\textbf{Dataset}} & \textbf{TS} & \textbf{Book} & \textbf{FB} & \textbf{OSM} \\
        \hhline{-|----}
        PoCo-Tree, uncompressed & 372.5 & 372.5 & 372.5 & 372.5 \\
        PoCo-Tree, compressed (FOR+BP)       & 756.3 & 488.6 & 822.1 & 497.0 \\
        PoCo-Tree, compressed (Delta+BP)     & 688.4 & 572.1 & 967.0 & 534.2 \\
        \hline
        B-Tree, uncompressed    & 151.2 & 151.2 & 151.2 & 151.2 \\
        B-Tree, compressed (FOR+BP)          & 312.8 & 240.5 & 334.6 & 246.1 \\
        B-Tree, compressed (Delta+BP)        & 349.6 & 269.5 & 372.9 & 259.4 \\
        \bottomrule
    \end{tabular}\vspace{0.06in}
\end{table}

\noindent\textbf{Compression effectiveness.}
To further characterize \work's space efficiency relative to B-Tree, particularly when combined with key compression, we compare the average number of keys stored per non-leaf page in both indexes. 
Table~\ref{tab:keys_per_nonleaf} reports the results.

Without compression, \work stores approximately 373 keys per page, compared with 151 for B-Tree, achieving a 2.4$\times$ increase in page capacity.
This improvement results from pointer coalescing, which reduces pointer storage overhead and allows \work to accommodate more keys per page.
Key compression further increases page capacity for both indexes. Notably, compression is particularly effective for \work on the TS and FB datasets, increasing the number of keys per page by up to 2.6$\times$ compared with its uncompressed configuration.
Furthermore, compressed \work stores up to 2.6$\times$ as many keys per page as compressed B-Tree across the datasets.

Overall, these results demonstrate that pointer coalescing and key compression complement each other, increasing node fan-out and reducing index footprint.

\begin{figure}[t]
    \centering
    \includegraphics[width=0.98\linewidth]{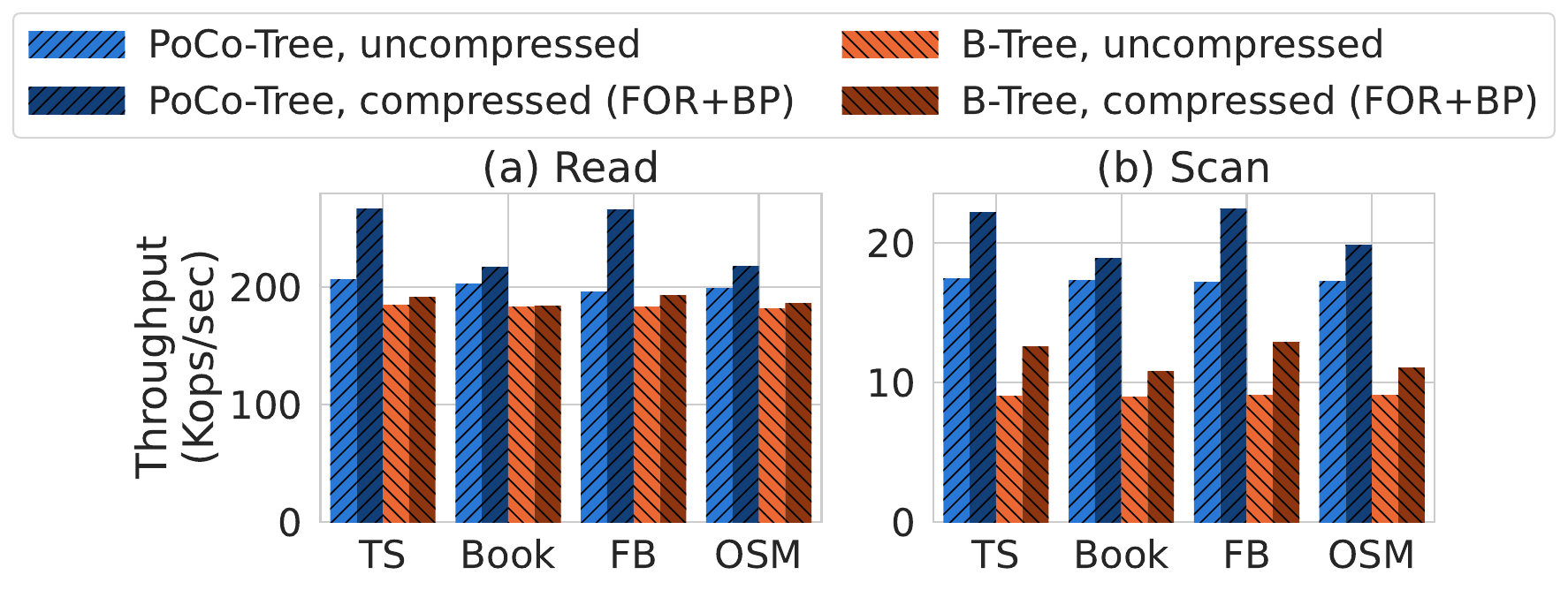}
    \caption{Throughput of compressed indexes using frame-of-reference encoding and bit-packing.}
    \label{fig:compression_throughput_for}
\end{figure}

\noindent\textbf{Index performance.}
Finally, we evaluate the performance of the indexes with compression enabled.

Figure~\ref{fig:compression_throughput_for} shows the throughput of compressed \work and B-Tree using FOR encoding and bit-packing, alongside their uncompressed counterparts, under the Read and Scan workloads.
Both compressed \work and B-Tree achieve higher throughput than their uncompressed counterparts.
In particular, \work exhibits larger improvements on the TS and FB datasets.
Pointer coalescing allows \work to accommodate more keys per page than B-Tree, 
and key compression complements pointer coalescing by further increasing page capacity. Together, these techniques allow compressed \work to achieve an index height of 3, while compressed B-Tree retains a height of 4.

\begin{figure}[t]
    \centering
    \includegraphics[width=0.98\linewidth]{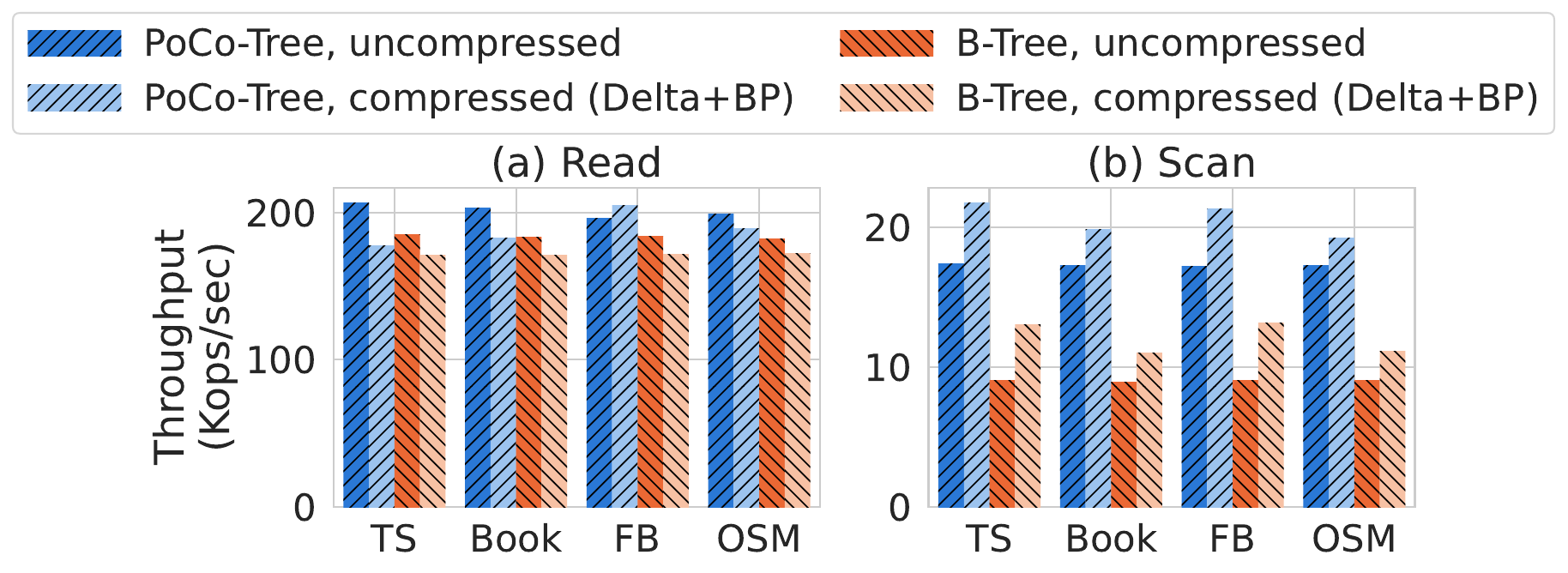}
    \caption{Throughput of compressed indexes using delta encoding and bit-packing.}
    \label{fig:compression_throughput_delta}
\end{figure}

Figure~\ref{fig:compression_throughput_delta} shows index throughput with delta encoding and bit-packing.
Unlike FOR encoding, which allows each key to be decoded independently using a shared base value, delta encoding stores the differences between consecutive keys, requiring the preceding keys to be decoded before the next key can be reconstructed. This dependency increases decoding overhead under the Read workload. This overhead is particularly notable for \work because its higher key compression rate makes the decoding process more computationally expensive. In contrast, both indexes continue to benefit from compression under the Scan workload, because sequential leaf scans naturally follow the encoded key order, while compression reduces the I/O required to retrieve subsequent keys.

\section{Related Work}
\label{sec:related}

\subsection{Conventional Indexes}
The data organization of an index plays an important role in query performance. B-Trees~\cite{btree1979} organize keys hierarchically and maintain linked leaf nodes, enabling efficient sequential scans. Trie-based indexes, such as ART~\cite{art2013} and HOT~\cite{hot2018}, organize keys based on their digit representations to enable efficient key navigation. Masstree~\cite{masstree2012} combines trie-based organization with B-Tree nodes. While \work enhances the B-Tree organization by grouping multiple contiguous pages into a block, it is not inherently tied to conventional B-Tree structures. The key ideas of \work can be applied to the other indexing techniques without changing their underlying design principles.

CSB+-Trees~\cite{csstree1999,csbtree2000} share a similar idea with \work by organizing nodes in contiguous memory regions and replacing individual child pointers with a single pointer to the first child in each group. However, CSB+-Trees are designed for main-memory indexing and primarily target cache efficiency. Their cache-line-sized nodes (e.g., 64 bytes) result in far more nodes than a page-based index, offsetting the pointer savings from node grouping.
Moreover, their pre-allocation strategy does not address how to maintain space utilization as the index grows through subsequent insertions. 
In contrast, \work focuses on reducing pointer storage overhead by grouping multiple contiguous pages into a block. This frees space for additional keys, increasing node fan-out while preserving efficient page-level data access. This design supports both disk-oriented and in-memory indexing. It further incorporates dynamic block sizing and adaptive redistribution to improve space utilization at both the block and page levels.

\subsection{Learned Indexes}

Learned indexes exploit key distributions to reduce index storage overhead by modeling the mapping from keys to record positions. RMI~\cite{rmi} demonstrates the potential of applying machine learning models to indexing. Subsequent designs, including FITing-Tree~\cite{fitingtree}, PGM~\cite{pgm}, and RadixSpline~\cite{radixspline}, explore different model structures to improve indexing efficiency. 

Despite their promising results, learned indexes face challenges in supporting dynamic workloads and disk-resident indexing, where prediction errors and structural modifications can incur additional storage and maintenance overhead. A recent study~\cite{index_study} further investigates the performance of learned indexes in disk-resident systems, highlighting the importance of index organization, data layout, and scan efficiency. In contrast, \work builds on the well-established B-Tree organization, achieving efficient query performance independently of key distributions, and reduces index storage overhead through pointer coalescing and key compression.

\subsection{Data Compression}

Data compression techniques primarily reduce storage overhead by exploiting patterns in their representations. For numerical values, frame-of-reference encoding~\cite{frame_of_reference, adaptive_lossless_compression} and delta encoding~\cite{delta, gorilla} represent values as offsets from a base or differences between consecutive values, respectively. These techniques are often combined with bit-packing to encode values using fewer bits. Run-length encoding~\cite{rle} and dictionary encoding~\cite{dictionary} further exploit repeated values and shared representations.

For variable-length values, prefix compression~\cite{prefixbtree} stores shared prefixes only once, while suffix truncation~\cite{btreetechniques} eliminates redundant trailing bytes. FSST~\cite{fsst} uses a symbol table of frequent byte sequences to compress strings. These techniques are commonly used in B-Tree indexes to reduce key storage overhead~\cite{btreecompression}.

These compression techniques are complementary to \work and can be applied alongside its pointer coalescing mechanism. While compression techniques primarily reduce key storage, \work additionally reduces pointer storage by grouping physically contiguous pages into blocks. By addressing both sources of storage overhead, \work can further improve index storage efficiency.

\section{Conclusion}
\label{sec:conclusion}

In this paper, we present \work, a pointer-coalesced tree index designed to improve storage efficiency by reducing pointer overhead. By grouping physically contiguous child pages into blocks, \work replaces individual page pointers with a single block pointer while preserving page-level data access for efficient query processing. We further introduce two optimization techniques, dynamic block sizing and adaptive redistribution, to improve the space efficiency of \work by optimizing its block-based organization based on page occupancy and data locality.
Our evaluation across multiple datasets and workloads demonstrates that \work improves index storage efficiency while outperforming state-of-the-art indexes.



\bibliographystyle{ACM-Reference-Format}
\bibliography{sample}

@String{Computing = "Computing" }

@String{Computer = "{IEEE} Computer" }

@article{db2eventstore,
    author = {Garcia-Arellano, Christian and Roumani, Hamdi and Sidle, Richard and Tiefenbach, Josh and Rakopoulos, Kostas and Sayyid, Imran and Storm, Adam and Barber, Ronald and Ozcan, Fatma and Zilio, Daniel and Cheung, Alexander and Gershinsky, Gidon and Pirahesh, Hamid and Kalmuk, David and Tian, Yuanyuan and Spilchen, Matthew and Pham, Lan and Pepper, Darren and Lushi, Gal},
    title = {Db2 Event Store: a purpose-built IoT database engine},
    year = {2020},
    publisher = {VLDB Endowment},
    volume = {13},
    number = {12},
    journal = {Proc. VLDB Endow.},
    month = {aug},
    pages = {3299–3312}
}

@inproceedings{btreetechniques,
    author={Graefe, Goetz and Kuno, Harumi},
    booktitle={2011 IEEE 27th International Conference on Data Engineering}, 
    title={Modern B-tree techniques}, 
    year={2011},
    pages={1370-1373},
}

@article{btree1979,
    author = {Comer, Douglas},
    title = {Ubiquitous B-Tree},
    year = {1979},
    publisher = {Association for Computing Machinery},
    address = {New York, NY, USA},
    volume = {11},
    number = {2},
    journal = {ACM Comput. Surv.},
    month = {jun},
    pages = {121–137},
}

@inproceedings{csstree1999,
    author = {Rao, Jun and Ross, Kenneth A.},
    title = {Cache conscious indexing for decision-support in main memory},
    year = {1999},
    publisher = {Morgan Kaufmann Publishers Inc.},
    address = {San Francisco, CA, USA},
    booktitle = {Proceedings of the 25th International Conference on Very Large Data Bases},
    pages = {78–89},
    series = {VLDB '99}
}

@inproceedings{csbtree2000,
    author = {Rao, Jun and Ross, Kenneth A.},
    title = {Making B+-Trees cache conscious in main memory},
    year = {2000},
    publisher = {Association for Computing Machinery},
    address = {New York, NY, USA},
    booktitle = {Proceedings of the 2000 ACM SIGMOD International Conference on Management of Data},
    pages = {475–486},
    location = {Dallas, Texas, USA},
    series = {SIGMOD '00}
}

@article{iotdata2013,
    author = {Abu-Elkheir, Mervat and Hayajneh, M. and Abu Ali, Najah},
    year = {2013},
    month = {11},
    pages = {15582-612},
    title = {Data management for the internet of things: design primitives and solution},
    volume = {13},
    journal = {Sensors (Basel, Switzerland)},
}

@inproceedings{art2013,
    author={Leis, Viktor and Kemper, Alfons and Neumann, Thomas},
    booktitle={2013 IEEE 29th International Conference on Data Engineering (ICDE)}, 
    title={The adaptive radix tree: ARTful indexing for main-memory databases}, 
    year={2013},
    pages={38--49},
}

@inproceedings{masstree2012,
    author = {Mao, Yandong and Kohler, Eddie and Morris, Robert Tappan},
    title = {Cache craftiness for fast multicore key-value storage},
    year = {2012},
    publisher = {Association for Computing Machinery},
    address = {New York, NY, USA},
    booktitle = {Proceedings of the 7th ACM European Conference on Computer Systems},
    pages = {183-–196},
    location = {Bern, Switzerland},
    series = {EuroSys '12}
}

@inproceedings{bepsilontree,
    author = {Brodal, Gerth Stolting and Fagerberg, Rolf},
    title = {Lower bounds for external memory dictionaries},
    year = {2003},
    publisher = {Society for Industrial and Applied Mathematics},
    address = {USA},
    booktitle = {Proceedings of the Fourteenth Annual ACM-SIAM Symposium on Discrete Algorithms},
    pages = {546–554},
    location = {Baltimore, Maryland},
    series = {SODA '03}
}

@inproceedings{openbwtree2018,
    author = {Wang, Ziqi and Pavlo, Andrew and Lim, Hyeontaek and Leis, Viktor and Zhang, Huanchen and Kaminsky, Michael and Andersen, David G.},
    title = {Building a Bw-Tree takes more than just buzz words},
    year = {2018},
    publisher = {Association for Computing Machinery},
    address = {New York, NY, USA},
    booktitle = {Proceedings of the 2018 International Conference on Management of Data},
    pages = {473–-488},
    location = {Houston, TX, USA},
    series = {SIGMOD '18}
}

@inproceedings{hot2018,
    author = {Binna, Robert and Zangerle, Eva and Pichl, Martin and Specht, G\"{u}nther and Leis, Viktor},
    title = {HOT: a height optimized trie index for main-memory database systems},
    year = {2018},
    publisher = {Association for Computing Machinery},
    address = {New York, NY, USA},
    booktitle = {Proceedings of the 2018 International Conference on Management of Data},
    pages = {521-–534},
    location = {Houston, TX, USA},
    series = {SIGMOD '18}
}

@inproceedings{surf2018,
    author = {Zhang, Huanchen and Lim, Hyeontaek and Leis, Viktor and Andersen, David G. and Kaminsky, Michael and Keeton, Kimberly and Pavlo, Andrew},
    title = {SuRF: practical range query filtering with fast succinct tries},
    year = {2018},
    publisher = {Association for Computing Machinery},
    address = {New York, NY, USA},
    booktitle = {Proceedings of the 2018 International Conference on Management of Data},
    pages = {323–336},
    location = {Houston, TX, USA},
    series = {SIGMOD '18}
}

@inproceedings{cloudlab,
    title     = "The design and operation of {CloudLab}",
    author    = "Dmitry Duplyakin and Robert Ricci and Aleksander Maricq and Gary Wong and Jonathon Duerig and Eric Eide and Leigh Stoller and Mike Hibler and David Johnson and Kirk Webb and Aditya Akella and Kuangching Wang and Glenn Ricart and Larry Landweber and Chip Elliott and Michael Zink and Emmanuel Cecchet and Snigdhaswin Kar and Prabodh Mishra",
    booktitle = "Proceedings of the {USENIX} Annual Technical Conference (ATC)",
    pages     = "1--14",
    year      = 2019,
    month     = jul,
}

@article{bftree,
    author = {Hao, Xiangpeng and Chandramouli, Badrish},
    title = {Bf-Tree: a modern read-write-optimized concurrent larger-than-memory range index},
    year = {2024},
    issue_date = {July 2024},
    publisher = {VLDB Endowment},
    volume = {17},
    number = {11},
    journal = {Proc. VLDB Endow.},
    month = jul,
    pages = {3442–3455},
    numpages = {14}
}

@article{blinkhash,
author = {Cha, Hokeun and Hao, Xiangpeng and Wang, Tianzheng and Zhang, Huanchen and Akella, Aditya and Yu, Xiangyao},
title = {Blink-hash: an adaptive hybrid index for in-memory time-series databases},
year = {2023},
issue_date = {February 2023},
publisher = {VLDB Endowment},
volume = {16},
number = {6},
journal = {Proc. VLDB Endow.},
month = feb,
pages = {1235–1248},
numpages = {14}
}

@inproceedings{fitingtree,
    author = {Galakatos, Alex and Markovitch, Michael and Binnig, Carsten and Fonseca, Rodrigo and Kraska, Tim},
    title = {FITing-Tree: a data-aware index structure},
    year = {2019},
    publisher = {Association for Computing Machinery},
    address = {New York, NY, USA},
    booktitle = {Proceedings of the 2019 International Conference on Management of Data},
    pages = {1189–1206},
    numpages = {18},
    location = {Amsterdam, Netherlands},
    series = {SIGMOD '19}
}

@article{btreecompression,
    author = {Gao, Chuqing and Ballijepalli, Shreya and Wang, Jianguo},
    title = {Revisiting B-tree compression: an experimental study},
    year = {2024},
    issue_date = {June 2024},
    publisher = {Association for Computing Machinery},
    address = {New York, NY, USA},
    volume = {2},
    number = {3},
    journal = {Proc. ACM Manag. Data},
    month = may,
    articleno = {169},
    numpages = {25},
}

@misc{sosd,
    title={SOSD: A benchmark for learned indexes}, 
    author={Andreas Kipf and Ryan Marcus and Alexander van Renen and Mihail Stoian and Alfons Kemper and Tim Kraska and Thomas Neumann},
    year={2019},
    eprint={1911.13014},
    archivePrefix={arXiv},
    primaryClass={cs.DB},
    url={https://arxiv.org/abs/1911.13014}, 
}

@article{index_study,
    author = {Lan, Hai and Bao, Zhifeng and Culpepper, J. Shane and Borovica-Gajic, Renata},
    title = {Updatable learned indexes meet disk-resident DBMS - from evaluations to design choices},
    year = {2023},
    issue_date = {June 2023},
    publisher = {Association for Computing Machinery},
    address = {New York, NY, USA},
    volume = {1},
    number = {2},
    journal = {Proc. ACM Manag. Data},
    month = jun,
    articleno = {139},
    numpages = {22},
}

@article{luw,
    author = {Bhattacharjee, Bishwaranjan and Lim, Lipyeow and Malkemus, Timothy and Mihaila, George and Ross, Kenneth and Lau, Sherman and McArthur, Cathy and Toth, Zoltan and Sherkat, Reza},
    title = {Efficient index compression in DB2 LUW},
    year = {2009},
    issue_date = {August 2009},
    publisher = {VLDB Endowment},
    volume = {2},
    number = {2},
    journal = {Proc. VLDB Endow.},
    month = aug,
    pages = {1462–1473},
    numpages = {12}
}

@article{prefixbtree,
    title={Prefix B-trees},
    author={Rudolf Bayer and Karl Unterauer},
    journal={ACM Transactions on Database Systems (TODS)},
    year={1977},
    volume={2},
    pages={11 - 26},
}

@article{pkbtree,
    author = {Bohannon, Philip and Mcllroy, Peter and Rastogi, Rajeev},
    title = {Main-memory index structures with fixed-size partial keys},
    year = {2001},
    issue_date = {June 2001},
    publisher = {Association for Computing Machinery},
    address = {New York, NY, USA},
    volume = {30},
    number = {2},
    journal = {SIGMOD Rec.},
    month = may,
    pages = {163–174},
    numpages = {12},
}

@article{delta,
    author = {Daniel Lemire and Leonid Boytsov},
    title = {Decoding Billions of Integers per Second through Vectorization},
    journal = {Software: Practice and Experience},
    volume = {45},
    number = {1},
    pages = {1--29},
    year = {2015}
}

@article{gorilla,
    author = {Pelkonen, Tuomas and Franklin, Scott and Teller, Justin and Cavallaro, Paul and Huang, Qi and Meza, Justin and Veeraraghavan, Kaushik},
    title = {Gorilla: a fast, scalable, in-memory time series database},
    year = {2015},
    issue_date = {August 2015},
    publisher = {VLDB Endowment},
    volume = {8},
    number = {12},
    journal = {Proc. VLDB Endow.},
    month = aug,
    pages = {1816–1827},
    numpages = {12}
}

@inproceedings{alex,
    author = {Ding, Jialin and Minhas, Umar Farooq and Yu, Jia and Wang, Chi and Do, Jaeyoung and Li, Yinan and Zhang, Hantian and Chandramouli, Badrish and Gehrke, Johannes and Kossmann, Donald and Lomet, David and Kraska, Tim},
    title = {ALEX: an updatable adaptive learned index},
    year = {2020},
    publisher = {Association for Computing Machinery},
    address = {New York, NY, USA},
    booktitle = {Proceedings of the 2020 ACM SIGMOD International Conference on Management of Data},
    pages = {969–984},
    numpages = {16},
    location = {Portland, OR, USA},
    series = {SIGMOD '20}
}

@article{learnedindex_benchmark,
    author = {Marcus, Ryan and Kipf, Andreas and van Renen, Alexander and Stoian, Mihail and Misra, Sanchit and Kemper, Alfons and Neumann, Thomas and Kraska, Tim},
    title = {Benchmarking learned indexes},
    year = {2020},
    issue_date = {September 2020},
    publisher = {VLDB Endowment},
    volume = {14},
    number = {1},
    journal = {Proc. VLDB Endow.},
    month = sep,
    pages = {1–13},
    numpages = {13}
}

@article{lipp,
    author = {Wu, Jiacheng and Zhang, Yong and Chen, Shimin and Wang, Jin and Chen, Yu and Xing, Chunxiao},
    title = {Updatable learned index with precise positions},
    year = {2021},
    issue_date = {April 2021},
    publisher = {VLDB Endowment},
    volume = {14},
    number = {8},
    journal = {Proc. VLDB Endow.},
    month = apr,
    pages = {1276–1288},
    numpages = {13}
}

@article{pgm,
    author = {Ferragina, Paolo and Vinciguerra, Giorgio},
    title = {The PGM-index: a fully-dynamic compressed learned index with provable worst-case bounds},
    year = {2020},
    issue_date = {April 2020},
    publisher = {VLDB Endowment},
    volume = {13},
    number = {8},
    journal = {Proc. VLDB Endow.},
    month = apr,
    pages = {1162–1175},
    numpages = {14}
}

@inproceedings{btreecaching,
    author = {Lomet, David},
    title = {B-tree page size when caching is considered},
    year = {1998},
    month = {January},
    publisher = {Association for Computing Machinery, Inc.},
}

@misc{rmi,
      title={The Case for Learned Index Structures}, 
      author={Tim Kraska and Alex Beutel and Ed H. Chi and Jeffrey Dean and Neoklis Polyzotis},
      year={2018},
      eprint={1712.01208},
      archivePrefix={arXiv},
      primaryClass={cs.DB},
      url={https://arxiv.org/abs/1712.01208}, 
}

@article{disk_learnedinex,
    author = {Zhang, Jiaoyi and Su, Kai and Zhang, Huanchen},
    title = {Making In-Memory Learned Indexes Efficient on Disk},
    year = {2024},
    issue_date = {June 2024},
    publisher = {Association for Computing Machinery},
    address = {New York, NY, USA},
    volume = {2},
    number = {3},
    month = may,
    articleno = {151},
    numpages = {26},
}

@inproceedings{agenticDB,
    address = {Amsterdam, Netherlands},
    series = {{CIDR} '26},
    title = {{Supporting Our AI Overlords: Redesigning Data Systems to be Agent-First}},
    booktitle = {Proceedings of the {Conference} on {Innovative} {Data} {Systems} {Research}},
    author = {Liu, Shu and Ponnapalli, Soujanya and Shankar, Shreya and Zeighami, Sepanta and Zhu, Alan and Agarwal, Shubham and Chen, Ruiqi and Suwito, Samion and Yuan, Shuo and Stoica, Ion and Zaharia, Matei and Cheung, Alvin and Crooks, Natacha and Gonzalez, Joseph E. and Parameswaran, Aditya G.},
    year = {2026}
}

@inproceedings{meta_data_storage_ingestion,
    author = {Zhao, Mark and Agarwal, Niket and Basant, Aarti and Gedik, Bu{\u g}ra and Pan, Satadru and Ozdal, Mustafa and Komuravelli, Rakesh and Pan, Jerry and Bao, Tianshu and Lu, Haowei and Narayanan, Sundaram and Langman, Jack and Wilfong, Kevin and Rastogi, Harsha and Wu, Carole-Jean and Kozyrakis, Christos and Pol, Parik},
    title = {Understanding data storage and ingestion for large-scale deep recommendation model training: industrial product},
    year = {2022},
    publisher = {Association for Computing Machinery},
    address = {New York, NY, USA},
    booktitle = {Proceedings of the 49th Annual International Symposium on Computer Architecture},
    pages = {1042–1057},
    numpages = {16},
    location = {New York, New York},
    series = {ISCA '22}
}

@article{adaptive_lossless_compression,
    author = {Afroozeh, Azim and Kuffo, Leonardo X. and Boncz, Peter},
    title = {ALP: Adaptive Lossless floating-Point Compression},
    year = {2023},
    issue_date = {December 2023},
    publisher = {Association for Computing Machinery},
    address = {New York, NY, USA},
    volume = {1},
    number = {4},
    journal = {Proc. ACM Manag. Data},
    month = dec,
    articleno = {230},
    numpages = {26}
}

@inproceedings{frame_of_reference,
    author={Goldstein, J. and Ramakrishnan, R. and Shaft, U.},
    booktitle={Proceedings 14th International Conference on Data Engineering}, 
    title={Compressing relations and indexes}, 
    year={1998},
    pages={370-379}
}

@inproceedings{radixspline,
    author = {Kipf, Andreas and Marcus, Ryan and van Renen, Alexander and Stoian, Mihail and Kemper, Alfons and Kraska, Tim and Neumann, Thomas},
    title = {RadixSpline: a single-pass learned index},
    year = {2020},
    isbn = {9781450380294},
    publisher = {Association for Computing Machinery},
    address = {New York, NY, USA},
    booktitle = {Proceedings of the Third International Workshop on Exploiting Artificial Intelligence Techniques for Data Management},
    articleno = {5},
    numpages = {5},
    location = {Portland, Oregon},
    series = {aiDM '20}
}

@article{film,
    author = {Ma, Chaohong and Yu, Xiaohui and Li, Yifan and Meng, Xiaofeng and Maoliniyazi, Aishan},
    title = {FILM: a fully learned index for larger-than-memory databases},
    year = {2022},
    issue_date = {November 2022},
    publisher = {VLDB Endowment},
    volume = {16},
    number = {3},
    journal = {Proc. VLDB Endow.},
    month = nov,
    pages = {561–573},
    numpages = {13}
}

@inproceedings{dictionary,
    author = {Binnig, Carsten and Hildenbrand, Stefan and F{\"a}rber, Franz},
    title = {Dictionary-based order-preserving string compression for main memory column stores},
    year = {2009},
    publisher = {Association for Computing Machinery},
    address = {New York, NY, USA},
    booktitle = {Proceedings of the 2009 ACM SIGMOD International Conference on Management of Data},
    pages = {283–296},
    numpages = {14},
    location = {Providence, Rhode Island, USA},
    series = {SIGMOD '09}
}

@article{fsst,
    author = {Boncz, Peter and Neumann, Thomas and Leis, Viktor},
    title = {FSST: fast random access string compression},
    year = {2020},
    issue_date = {August 2020},
    publisher = {VLDB Endowment},
    volume = {13},
    number = {12},
    journal = {Proc. VLDB Endow.},
    month = jul,
    pages = {2649–2661},
    numpages = {13}
}

@article{rle,
    author    = {Solomon W. Golomb},
    title     = {Run-Length Encodings},
    journal   = {IEEE Transactions on Information Theory},
    volume    = {12},
    number    = {3},
    pages     = {399--401},
    year      = {1966}
}

@article{aries,
    author = {Mohan, C. and Haderle, Don and Lindsay, Bruce and Pirahesh, Hamid and Schwarz, Peter},
    title = {ARIES: a transaction recovery method supporting fine-granularity locking and partial rollbacks using write-ahead logging},
    year = {1992},
    issue_date = {March 1992},
    publisher = {Association for Computing Machinery},
    address = {New York, NY, USA},
    volume = {17},
    number = {1},
    journal = {ACM Trans. Database Syst.},
    month = mar,
    pages = {94–162},
    numpages = {69},
}

@article{btree_logging,
    author = {Graefe, Goetz},
    title = {A survey of B-tree logging and recovery techniques},
    year = {2012},
    issue_date = {February 2012},
    publisher = {Association for Computing Machinery},
    address = {New York, NY, USA},
    volume = {37},
    number = {1},
    journal = {ACM Trans. Database Syst.},
    month = mar,
    articleno = {1},
    numpages = {35}
}

\end{document}